\documentclass[prb,aps,twocolumn,superscriptaddress,amsmath,amssymb,floatfix,longbibliography]{revtex4-2}
\usepackage{graphicx,bm,booktabs,amsthm,array}
\usepackage[colorlinks=true,allcolors=blue]{hyperref}
\newcommand{\lean}[1]{\texttt{\detokenize{#1}}}
\newcommand{\don}{d_{\mathrm{on}}}
\newcommand{\kp}{k_p}
\newcommand{\etas}{\eta_s}
\newtheorem{theorem}{Theorem}
\newtheorem{proposition}{Proposition}
\begin{document}

\title{Supersonic fracture proved from the interatomic potential}

\author{Markus J. Buehler}
\email{mbuehler@mit.edu}
\affiliation{Department of Civil and Environmental Engineering, Massachusetts Institute of Technology, Cambridge, Massachusetts 02139, USA}
\affiliation{Department of Mechanical Engineering,\\ Massachusetts Institute of Technology, Cambridge, Massachusetts 02139, USA}
\affiliation{Center for Computational Science and Engineering, Schwarzman College of Computing, Massachusetts Institute of Technology, Cambridge, Massachusetts 02139, USA}
\date{\today}

\begin{abstract}
When the bonds near a crack tip are stiffer than the stretched material around it, the crack outruns the sound speed of that material, as atomistic simulations have shown. Here we prove that this supersonic fracture follows from the interatomic potential alone. For a chain of atoms bonded to a substrate and governed by undamped Newtonian dynamics, with a bilinear potential that makes the bonds at the tip stiffer than the prestretched material behind it, we prove that a steady crack exists that moves faster than the sound speed of the stretched material behind the tip, and that its speed is limited instead by the sound speed of the stiff bonds at the tip. The proof proceeds without any continuum fracture criterion and without damping, so the energy released beyond the bond energy leaves only as radiated waves and the crack speed is set by the atomic dynamics alone. We first derive the theory of the harmonic chain: the energy criterion of continuum fracture follows from the bond-snapping rule, and the steady crack exists, is unique, and has an exact fracture resistance whose excess over the bond energy is carried away by radiated waves. The supersonic crack is then established in two independent ways, by a computer-assisted argument at the parameters of earlier molecular dynamics simulations and by an analytic Wiener--Hopf argument valid over a range of speeds and for every material scale. All results are theorems of a Lean~4 library, checked by the proof assistant with no unproved steps and no axioms beyond the standard ones.
\end{abstract}

\maketitle

\section{Introduction}

When materials break, bonds rupture one by one near the tip of a crack. Classical continuum theory predicts a stress singularity at this tip, which is hard to reconcile with the finite strength of real chemical bonds, and it describes the crack through its energy balance: the crack advances when the energy flowing to its tip equals the fracture energy, and its speed is limited by the speed of the waves that carry this energy \cite{Griffith1921,Irwin1957,Rice1968,Freund1990,Broberg1999}. Real atomic bonds are strongly nonlinear, and experiments and large-scale atomistic simulations have shown that this picture then breaks down. The elastic properties near the tip govern the energy flow, and cracks can move faster than the sound speed of the surrounding material \cite{Gao1996,AbrahamGao2000,GaoHuangAbraham2001,BuehlerAbrahamGao2003,BuehlerGao2006,Rosakis1999,Petersan2004}.

In a material, the speed of sound plays a role similar to the speed of light in the universe: it is the speed at which atoms pass mechanical disturbances to their neighbors. A charged particle can outrun light in water and emits a cone of Cherenkov light; a crack can outrun sound in a material. When the bonds near the tip are stiffer than those in the far field, disturbances travel faster near the tip than in the surrounding material, and the crack rides this fast lane, breaking bonds faster than sound travels through its surroundings. In two and three dimensions the waves it sheds form the Mach cones of supersonic fracture \cite{AbrahamGao2000,BuehlerAbrahamGao2003}.

The one-dimensional model of fracture is the simplest setting in which these questions can be asked exactly. In the continuum form due to Hellan \cite{Hellan1984} a strained bar peels off a substrate. In the atomistic form \cite{BuehlerThesis,Buehler2008} the bar is a chain of atoms and the substrate bond is a spring that snaps at a critical stretch. Molecular dynamics (MD) of this chain shows cracks that obey the continuum formula at low speed, a fracture resistance that rises near the sound speed, and, when the bonds at the tip are stiffer than the prestretched material behind it, cracks that are supersonic with respect to the stretched material behind the tip \cite{BuehlerThesis,Buehler2008}. Discrete atomic models of this type have a long analytical history: lattice trapping \cite{Thomson1971}, and exact steady solutions by the Wiener--Hopf method \cite{Slepyan1981,Slepyan2002,MarderGross1995,KesslerLevine1999}.

These approaches leave the central question open, for different reasons. Atomistic simulations show supersonic cracks, but an atomistic simulation follows one trajectory of a finite, discretized, often damped system; it cannot rigorously establish that a steady supersonic state exists as a solution of Newton's equations, nor separate it from transients, boundary reflections, or numerical dissipation. Continuum theory imposes the fracture criterion $G=\Gamma$ by hand and replaces the discrete chain by a homogeneous medium, so it cannot account for the energy radiated by the atoms near the tip, and arguments based on the local elastic properties at the tip remain heuristic. The exact Wiener--Hopf solutions treat linear interactions with a single switch point, the crack tip, and their admissibility is checked numerically. A potential whose stiffness changes at large stretch adds a second switch point at an unknown position behind the tip, and the problem then has no closed-form solution. As a result, the claim that a crack can outrun the sound speed of the material behind it, with its speed set by the stiffness at the tip, has rested on simulation and heuristic reasoning; it has not been derived from the interatomic potential.

The gap is a general one in multiscale science, a field that touches on many systems of great relevance in engineering, materials science, biology and beyond. Multiscale modeling of materials usually follows a hierarchical paradigm: quantum mechanics is used to parametrize a force field, the force field drives molecular dynamics, and the results are passed upward to mesoscale and continuum models \cite{DREIDING1990,UFF1992,ReaxFF2001,BuehlerVanDuinGoddard2006,Buehler2008}. Concurrent methods such as the quasicontinuum approach couple atomistic and continuum regions in a single calculation \cite{Tadmor1996}. Both strategies are powerful, but both assume that the scales separate and that the information passed between them is complete; the link between scales is a modeling choice tested against simulation, not a mathematical derivation. Rigorous continuum limits exist for static problems, where the Cauchy--Born rule and the elastic energy of a crystal have been derived from atomistic models \cite{BlancLeBrisLions2002,EMing2007}. Dynamic fracture is the opposite case: the crack tip is a moving singularity in which the atomic and continuum scales do not separate, and energy flows between them through waves. A derivation across scales is most needed exactly here. This distinguishes the present approach from conventional multiscale modeling. Instead of transferring parameters or simulation results between separately constructed models, we establish explicit mathematical relationships that connect the scales.

Here we close this gap by deriving the full chain of reasoning, from the pair potential to the crack speed, as mathematics that a machine checks, with no step taken on trust. This establishes supersonic fracture as a property of undamped Newtonian dynamics with a stiff crack tip, independent of any numerical method, and it derives the continuum fracture criterion from Newton's equations. AI agents in collaboration with proof assistants now make this practical. Lean~4 \cite{Lean4} with the Mathlib library \cite{Mathlib} provides the analysis needed (complex analysis, Fourier inversion, compact operators), and formal reasoning is beginning to enter physics-based materials design \cite{FormalGen}. Large computer-assisted proofs in analysis and geometry \cite{Tucker2002,Hales2017} show that statements about specific nonlinear systems can be settled by certified computation. AI systems that work in Lean have recently changed the scale of what can be proved: they have resolved open Erd\H{o}s problems with fully formal proofs \cite{Erdos728}, produced a Lean-checked proof of finite-time blowup of the three-dimensional Navier--Stokes equations with smooth forcing \cite{OpenAINS2026,LeiRen2026}, and, in a proof developed with Claude and checked in Lean, a proof of the Riemann hypothesis \cite{Alpoge2026}. Here we bring these methods, together with AI agents, to the mechanics of materials and to the problem of dynamic fracture.

We report a Lean~4 library that formalizes one-dimensional fracture end to end. Every statement in this paper that is called a theorem or a proposition is a theorem of the library; its Lean name and source line are given in Table~S1 of the Supplementary Information (SI). No theorem uses \lean{sorry} (an unproved step) or an added axiom, and no continuum result enters an atomistic theorem as a hypothesis. The main results, each a theorem of the library, are the following.

(i) \emph{Statics and the continuum limit.} The discrete Griffith condition, the lattice-trapping load, the Cauchy--Born moduli and wave speeds, Hellan's moving-crack field, and a derivation of the energy criterion $G=\Gamma$ from the snapping rule (Sec.~\ref{sec:statics}).

(ii) \emph{The harmonic atomic chain.} Existence and uniqueness of the steady crack for all speeds between half the sound speed and the sound speed, the exact resistance $R(v)$ and radiated wave, and admissibility of the solution for soft substrate springs (Sec.~\ref{sec:harmonic}).

(iii) \emph{The biharmonic atomic chain.} The local sound speed at the tip limits the crack; explicit speed limits; and existence of an undamped supersonic steady crack at fixed stiffness ratios, proved with machine-checked numerical certificates at Mach~1.9 and near Mach~1.87 and analytically on the speed range Mach~1.949 to 1.955 (Sec.~\ref{sec:biharmonic}).

Figure~\ref{fig:graph} shows how the files of the library build on each other, from the pair potential to the supersonic crack. Section~\ref{sec:discussion} discusses the scope of the results and directions for future work. Comparisons with MD are numerical checks; they are never part of a proof.

\section{Model}\label{sec:model}

Every material is made of atoms, and its stiffness, its strength and the way it breaks are set by the forces between them. Fracture makes this explicit: a crack advances by breaking one atomic bond after another, so the interatomic potential is the natural starting point for a theory of fracture \cite{BuehlerThesis,Buehler2008}. We take this first-principles view at the level of atoms. The model contains atoms, their masses and the forces between them; Newton's equations then determine everything else, including the fracture criterion, the fracture resistance and the crack speed. The potentials below are the simplest that carry the two features fracture needs: a finite bond strength and a stiffness that changes with stretch.

\begin{figure}[b]
\includegraphics[width=\columnwidth]{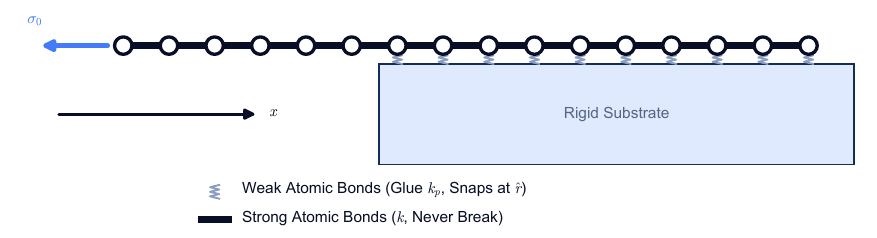}
\caption{The one-dimensional model of fracture: a chain of atoms with pair bonds, glued to a rigid substrate by springs that snap at the stretch $r$. The crack tip is the boundary between the debonded and the bonded part.}
\label{fig:model}
\end{figure}

Atoms of mass $m$ sit at spacing $a$ on a line (Fig.~\ref{fig:model}). Neighbors interact through a pair potential $\phi(d)$ of the bond stretch $d$. We treat the harmonic potential $\phi=kd^2/2$ and the biharmonic (bilinear) potential, whose force is
\begin{equation}
\sigma(d)=\begin{cases} k_0 d, & d\le \don,\\ k_0\don+k_1(d-\don), & d>\don,\end{cases}
\label{eq:bilinear}
\end{equation}
with onset stretch $\don$. For $k_1<k_0$ the bonds near the tip, stretched less than $\don$, are stiffer than the prestretched material behind it: the chain has a \emph{stiff tip}, the local hyperelastic stiffening of Ref.~\cite{BuehlerAbrahamGao2003}. For $k_1>k_0$ the tip bonds are the more compliant ones (\emph{compliant tip}). Each atom is tied to a rigid substrate by a spring of stiffness $\kp$ (the ``glue'') that snaps irreversibly when its stretch reaches $r$. The energy of one substrate bond is
\begin{equation}
\Gamma=\tfrac12 \kp r^2 ,
\end{equation}
which is the fracture energy $R_0=\kp r^2/(2a)$ per unit length of Refs.~\cite{BuehlerThesis,Buehler2008}. The debonded part of the chain is loaded to a strain $\varepsilon_0$ (force $F$).

The equations of motion are Newton's equations,
\begin{equation}
m\ddot u_n=\sigma(u_{n+1}-u_n)-\sigma(u_n-u_{n-1})-\kp u_n\,\chi_n(t),
\label{eq:newton}
\end{equation}
where $\chi_n(t)=1$ while the substrate spring of atom $n$ is intact and $0$ afterwards. A \emph{steady crack} at speed $w$ (in atomic spacings per unit time) is a solution of the form
\begin{equation}
u_n(t)=U(\eta),\qquad \eta=n-wt,
\label{eq:steady}
\end{equation}
with the glue acting exactly for $\eta>0$ and $U(0)=-r$. In the atomistic theorems lengths are measured in units of $a$, so $\varepsilon$ denotes both the stretch per bond and the strain. The Cauchy--Born continuum of the chain has modulus $E=ka$, density $\rho=m/a$, and wave speed $c=a\sqrt{k/m}$; for the bilinear chain $c_0$ and $c_1$ are the wave speeds of the two branches. The crack is called \emph{admissible} if every substrate spring ahead of the tip is stretched less than $r$, so that the springs snap in order and Eq.~\eqref{eq:steady} solves the snapping problem \eqref{eq:newton}.

\section{Statics and the continuum limit}\label{sec:statics}

\subsection{Griffith condition and lattice trapping}

For any pair potential with monotone force the uniformly stretched chain minimizes the energy, and breaking one more substrate bond lowers the total energy if and only if $F d^*-\phi(d^*)>\gamma$, where $d^*$ is the stretch at force $F$ and $\gamma$ the substrate bond energy. For the harmonic chain this is the Griffith condition
\begin{equation}
\frac{F^2}{2k}>\gamma .
\end{equation}
The atomic chain with substrate springs remains intact at this load: all substrate springs are intact in equilibrium if and only if
\begin{equation}
\frac{F^2}{2k}\le\frac{\gamma}{\lambda},\qquad \lambda^2-\Bigl(2+\frac{\kp}{k}\Bigr)\lambda+1=0,\quad 0<\lambda<1,
\end{equation}
and that equilibrium is unique among bounded ones. The initiation load exceeds the Griffith load by the lattice-trapping factor $1/\lambda$ \cite{Thomson1971}, and $\lambda\to1$ as $\kp/k\to0$. This is the convergence to the Griffith prediction for soft glue seen in MD \cite{Buehler2008}.

\subsection{Cauchy--Born limit and Hellan's solution}

Plane waves solve the harmonic chain when $m\omega^2=4k\sin^2(qa/2)$; no wave of the chain is faster than $c=a\sqrt{k/m}=\sqrt{E/\rho}$, and at fixed $E$ and $\rho$ the dispersion relation converges to $\omega=c|q|$ as $a\to0$. The biharmonic chain has the bilinear continuum law with moduli $k_0a$, $k_1a$.

\begin{figure}[!htb]
\includegraphics[width=0.85\columnwidth]{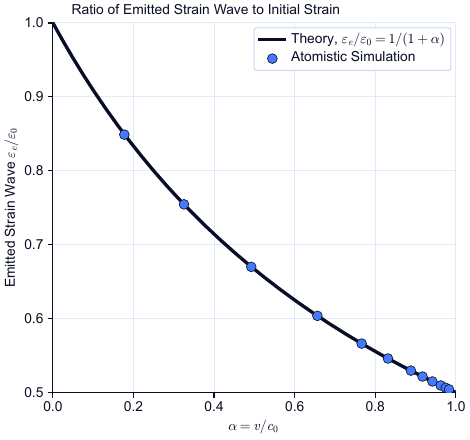}
\caption{Strain emitted behind the crack tip, relative to the initial strain, against crack speed, as in Fig.~6.14 of Ref.~\cite{Buehler2008}. Line: Eq.~\eqref{eq:hellan}, $\varepsilon_e/\varepsilon_0=1/(1+\alpha)$ (theorem for the continuum bar). Symbols: MD of the harmonic chain with $\kp=0.1\,k$, a numerical check.}
\label{fig:emitted}
\end{figure}

For the continuum bar we prove the properties of Hellan's moving-crack field \cite{Hellan1984}. With $\alpha=v/c$, the strain behind the tip and the energy release rate are
\begin{equation}
\frac{\varepsilon_t}{\varepsilon_0}=\frac{1}{1+\alpha},\qquad G=G_0\,\frac{1-\alpha}{1+\alpha},\qquad G_0=\frac{E\varepsilon_0^2}{2},
\label{eq:hellan}
\end{equation}
which are Eqs.~(6.47) and (6.50) of Ref.~\cite{Buehler2008}. The equation $G(v)=\Gamma$ has a solution $0\le v<c$ if and only if $\Gamma\le G_0$, and then
\begin{equation}
v=c\,\frac{G_0-\Gamma}{G_0+\Gamma}.
\label{eq:speed}
\end{equation}
The field sampled on the atomic chain satisfies Newton's equations exactly at every atom away from the unloading front and the tip, for any pair potential. Figure~\ref{fig:emitted} compares the emitted strain of Eq.~\eqref{eq:hellan} with MD of the atomic chain, in the format of Fig.~6.14 of Ref.~\cite{Buehler2008}.

\subsection{The energy criterion follows from the snapping rule}

Equation~\eqref{eq:speed} uses the criterion $G=\Gamma$, an energy statement. The atomistic rule is local, since a spring snaps when its stretch reaches $r$, and we derive the energy criterion from this local rule. Let the bonded part be the Cauchy--Born continuum on the elastic foundation $\kappa=\kp/a$, $\rho u_{tt}=\sigma(u_x)_x-\kappa u$, with a steady profile $u=U(x-vt)$.

\begin{proposition}[Cohesive first integral]\label{prop:cohesive}
For any material with strain energy $W$, $W'=\sigma$, and any steady profile of the bonded part that decays ahead of the tip,
\begin{equation}
\sigma(\varepsilon_t)\varepsilon_t-W(\varepsilon_t)-\tfrac12\rho v^2\varepsilon_t^2=\tfrac12\kappa\,U(0)^2 .
\end{equation}
With the tip spring at its snapping stretch the right side is $\Gamma$ per unit length: $G(v)=\Gamma$.
\end{proposition}

For the harmonic bar the profile is explicit, $U=-r e^{-\mu\xi}$ with $\mu^2(E-\rho v^2)=\kappa$, and the far field and the bonded zone fit together with the tip spring at stretch $r$ if and only if $\Gamma\le G_0$ and Eq.~\eqref{eq:speed} holds. So in the continuum limit $R(v)=\Gamma$ for every crack that is slower than the waves of the bonded chain ahead of it. The width $1/\mu$ of the bonded zone shrinks to zero as $v\to c$; there the discreteness of the atoms must matter (Sec.~\ref{sec:harmonic}).

\subsection{Bilinear continuum}

For the bilinear law we prove the crack speed in the large-strain, small-strain, and mixed regimes, with limiting speed equal to the local wave speed, and two findings go beyond the textbook picture.

\emph{Compliant tip, $c_0<v<c_1$.} No wave of the bonded chain can run ahead of such a crack. The bonded part is at rest up to a shock that travels with the tip, and the first integral gains a term:
\begin{equation}
G=\Gamma+D(v),\qquad D(v)=\frac{(E_1-E_0)(\rho v^2-E_0)\,\varepsilon_{\mathrm{on}}^2}{2(E_1-\rho v^2)}>0 .
\end{equation}
The resistance exceeds the bond energy by the dissipation in the shock. MD of the atomic chain with a compliant tip follows this criterion, $R=\Gamma+D(v)$ (Sec.~S8 of the SI).

\emph{Stiff tip (the supersonic case of Refs.~\cite{BuehlerThesis,Buehler2008}).} The prestretched far field is compliant and a stiff zone surrounds the tip. For the exact solution of the bilinear continuum, a single unloading shock, we prove that the crack is slower than the local (stiff) wave speed and that every speed between the far-field and the local wave speed is attained. The estimate of the emitted strain from local elastic properties, $\varepsilon_t=\sigma_0/[E_l(1+\alpha_l)]$ [Eq.~(6.57) of Ref.~\cite{Buehler2008}], satisfies the jump conditions of the bilinear continuum if and only if the far field is on the linear branch, $\sigma_0=E_l\varepsilon_0$. Otherwise the exact emitted strain is larger and solves $\rho v^2\varepsilon_t^2=(\sigma_0-E_l\varepsilon_t)(\varepsilon_0-\varepsilon_t)$. The qualitative conclusions of the local-properties argument are unchanged.

\section{Steady crack of the harmonic atomic chain}\label{sec:harmonic}

We now leave the continuum and work with the atomic chain itself. Inserting Eq.~\eqref{eq:steady} into Eq.~\eqref{eq:newton} gives the advance--delay equation
\begin{equation}
mw^2U''(\eta)=k\,[U(\eta+1)-2U(\eta)+U(\eta-1)]-\kp U(\eta)\,\theta(\eta),
\label{eq:profile}
\end{equation}
with $\theta$ the unit step.

\subsection{Energy balance}

Equation~\eqref{eq:profile} has an exact first integral, a discrete analog of Proposition~\ref{prop:cohesive}. Behind the tip the free chain supports a wave that keeps pace with the crack, with wavenumber $\xi_1$ given by
\begin{equation}
mw^2\xi_1^2=2k(1-\cos\xi_1).
\label{eq:xi1}
\end{equation}
For any steady crack whose wake is $\varepsilon\eta+c_0+A\cos(\xi_1\eta+\varphi)$ we prove
\begin{equation}
\tfrac12(k-mw^2)\varepsilon^2=\tfrac12\kp r^2+\tfrac12kA^2\,[2(1-\cos\xi_1)-\xi_1\sin\xi_1].
\label{eq:balance}
\end{equation}
The left side is the energy released per bond by the wake strain $\varepsilon$, the first term on the right is the bond energy, and the last term, which is positive, is the energy radiated as a wave of the chain. Hence $R(v)\ge\Gamma$ in the atomic chain, with equality only without radiation.

\subsection{Exact resistance}

The bonded chain ahead of the tip has its own wavenumber at the crack speed,
\begin{equation}
\kp+2k(1-\cos\zeta_1)=mw^2\zeta_1^2 .
\label{eq:zeta1}
\end{equation}

\begin{theorem}[Resistance of the atomic chain]\label{thm:R}
Let $U$ solve Eq.~\eqref{eq:profile} with $U(0)=-r$, $\kp\neq0$, such that for some $C,\delta>0$: $|U|,|U'|\le Ce^{-\delta\eta}$ ahead of the tip, and behind the tip $U$ and $U'$ approach the wake $\varepsilon\eta+c_0+A\cos(\xi_1\eta+\varphi)$ and its derivative within $Ce^{\delta\eta}$, where $\xi_1\neq0$ satisfies Eq.~\eqref{eq:xi1}. Let $\zeta_1$ be real and satisfy Eq.~\eqref{eq:zeta1}. Then
\begin{equation}
\frac{R(v)}{\Gamma}\equiv\frac{(k-mw^2)\varepsilon^2}{\kp r^2}=\Bigl(\frac{\zeta_1}{\xi_1}\Bigr)^{2},
\label{eq:R}
\end{equation}
and the energy radiated per bond is $\Gamma[(\zeta_1/\xi_1)^2-1]$.
\end{theorem}

No continuum limit is taken in this result. For $k/4\le mw^2<k$ each of Eqs.~\eqref{eq:xi1} and \eqref{eq:zeta1} has exactly one positive root, and $\zeta_1>\xi_1$, so $R(v)$ is an explicit function of the atomistic parameters and the speed, and the crack always radiates. As $\kp/k\to0$, $\zeta_1\to\xi_1$ and $R\to\Gamma$: the continuum result of Sec.~\ref{sec:statics}. Steady solutions of this atomic chain were constructed by Slepyan with the Wiener--Hopf method \cite{Slepyan1981,Slepyan2002}; the resistance can be read from the factorized kernel. Our proof avoids the factorization: it shows that a product of the two half-line transforms is an entire, even function of at most quadratic growth, hence a quadratic by Liouville's theorem, and evaluates it at two points (Sec.~S4 of the SI).

\begin{figure}[!htb]
\includegraphics[width=\columnwidth]{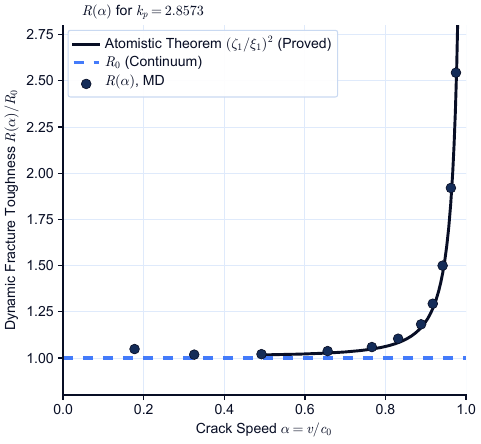}
\caption{Fracture resistance of the harmonic atomic chain against crack speed, $\kp/k=0.1$. Line: Theorem~\ref{thm:R}, $R/R_0=(\zeta_1/\xi_1)^2$, drawn where existence is proved ($v\ge c_0/2$). Dashed: continuum value. Symbols: MD (numerical check).}
\label{fig:R}
\end{figure}

Figure~\ref{fig:R} compares Eq.~\eqref{eq:R} with MD at $\kp/k=0.1$, with the theorem drawn over the range of speeds where existence is proved. The rise of the resistance near the sound speed, reported from MD in Refs.~\cite{BuehlerThesis,Buehler2008}, is the radiated wave; Fig.~S2 of the SI shows it in a single MD run. The amplitude of the wave behind the tip follows from Eqs.~\eqref{eq:balance} and \eqref{eq:R} with no fitted parameter (Fig.~\ref{fig:wake}).

\begin{figure*}[t]
\includegraphics[width=0.9\textwidth]{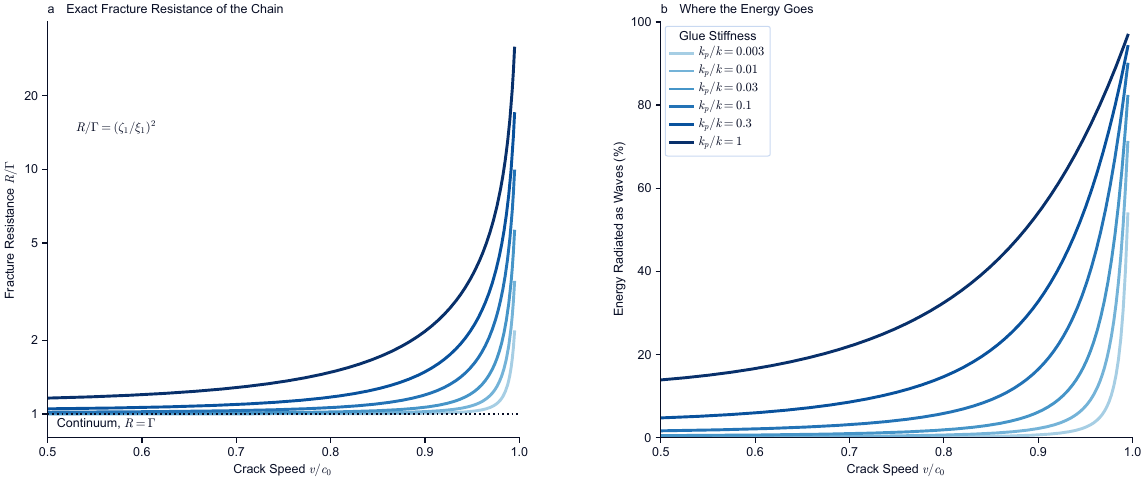}
\caption{Analytical results for the harmonic chain, Theorem~\ref{thm:R}; no simulation data. (a) Fracture resistance $R/\Gamma=(\zeta_1/\xi_1)^2$ against crack speed for six glue stiffnesses. Dotted: continuum value. (b) Share of the released energy radiated as a wave behind the tip, $1-\Gamma/R$.}
\label{fig:family}
\end{figure*}

\begin{figure*}[t]
\includegraphics[width=0.95\textwidth]{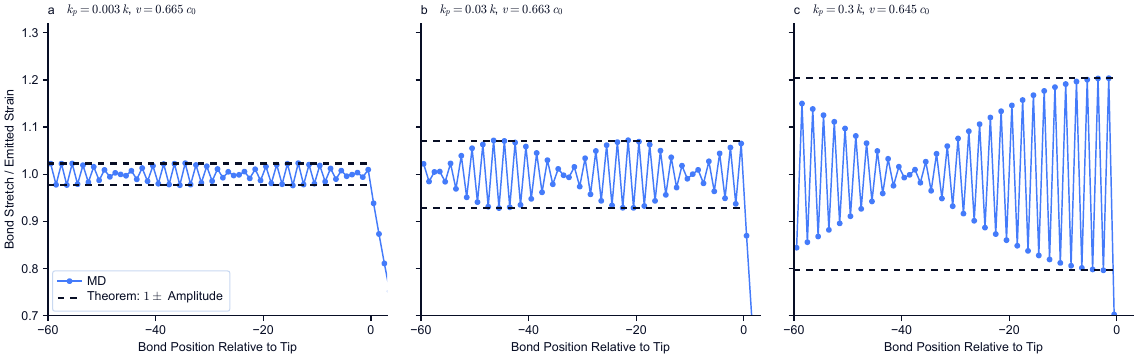}
\caption{The wave left behind the tip, for $\kp/k=0.003$, $0.03$, and $0.3$ at about $0.65\,c_0$: bond stretch divided by the wake strain $\varepsilon$ against position. Dashed: $1\pm$ the amplitude fixed by the radiated energy $\Gamma[(\zeta_1/\xi_1)^2-1]$ of Theorem~\ref{thm:R}. Symbols: MD, no fitted parameter.}
\label{fig:wake}
\end{figure*}

Figure~\ref{fig:family} shows Eq.~\eqref{eq:R} for six glue stiffnesses, together with the share $1-\Gamma/R$ of the released energy that is radiated. For soft glue the crack radiates almost nothing until it is close to the sound speed; for $\kp=k$ it already radiates 14\% at half the sound speed. As $v\to c_0$ nearly all of the released energy goes into the wave, for every glue stiffness. This is why the sound speed is approached but never reached.

\subsection{Existence, uniqueness, admissibility}

Theorem~\ref{thm:R} is a statement about every solution in a class, and the following two theorems show that this class has exactly one member.

\begin{theorem}[Existence]\label{thm:exist}
For $k>0$, $\kp>0$, any $r$, and any speed with $k/4\le mw^2<k$, there is a solution of Eq.~\eqref{eq:profile} with $U(0)=-r$, exponential decay ahead of the tip, and the one-wave wake of Theorem~\ref{thm:R}.
\end{theorem}

\begin{theorem}[Uniqueness]\label{thm:unique}
For $k/4\le mw^2<k$ and $\kp>0$, two solutions of that class with the same $r$ are equal.
\end{theorem}

\begin{theorem}[Admissibility for soft glue]\label{thm:adm}
For $k/4\le mw^2<k$, $0<\kp\le k/100$, and $r\neq0$, every steady crack of that class is admissible: all substrate springs ahead of the tip are stretched strictly less than $|r|$. The traveling wave is then an exact solution of the atomic chain with irreversibly snapping springs, with resistance \eqref{eq:R}.
\end{theorem}

The existence proof carries out the Wiener--Hopf construction in full (Sec.~S5 of the SI). Every steady crack of the harmonic atomic chain has $mw^2<k$: in the harmonic chain every steady crack is subsonic; a supersonic crack requires a stiff tip (Sec.~\ref{sec:biharmonic}). The threshold $k/100$ is explicit and uniform in the speed; numerically the crack is admissible well beyond it. It covers $\kp/k=0.003$ and $0.01$ used in Ref.~\cite{Buehler2008}; $\kp/k=0.1$ is covered in Sec.~\ref{sec:biharmonic}. For soft glue the resistance of the atomic chain is the continuum value plus a small, explicitly bounded radiation term: for $0<\kp\le k/400$,
\begin{equation}
\begin{gathered}
\Gamma\le R\le\Gamma\Bigl[1+\frac{\kp}{k}\,C(v)\Bigr],\\
C(v)=\frac{k}{12(k-mw^2)}\Bigl(\frac{k}{k-mw^2}+7.32\Bigr).
\end{gathered}
\label{eq:soft}
\end{equation}
For speeds below half the sound speed several waves appear ahead of and behind the tip. The resistance formula generalizes to products of wavenumbers (Sec.~S4 of the SI), but for this chain the steady solutions at low speed are known numerically to violate the snapping criterion \cite{Gorbushin2018}, and we prove no existence there.

\section{Biharmonic atomic chain: the local sound speed and supersonic cracks}\label{sec:biharmonic}

\subsection{The tip sees the stiff bonds}

Take the atomic chain with a stiff tip, $k_1<k_0$. If no bond is stretched beyond $\don$, a steady solution of the bilinear atomic chain is a solution of the harmonic atomic chain with $k=k_0$, and Theorems~\ref{thm:R}--\ref{thm:adm} apply. We prove that for $k_0/4\le mw^2<k_0$ there is $r_0>0$, proportional to $\don$, such that for $|r|\le r_0$ such a crack exists. This includes speeds with $k_1<mw^2$:
\begin{equation}
\sqrt{k_1/m}<w<\sqrt{k_0/m}.
\end{equation}
The resistance and the speed limit are set by the tip stiffness alone. For soft glue ($\kp\le k_0/1000$) the bound on $r$ is explicit.

\subsection{Speed limits}

The next question is how fast such a crack can be. If every bond stretch of a steady crack stays at or below $\don$, then
\begin{equation}
\kp r^2<(k_0-mw^2)\,\don^2,\qquad\text{i.e.}\quad w<c_0\sqrt{1-\frac{\kp r^2}{k_0\don^2}} .
\label{eq:limit}
\end{equation}
The same limit holds without that assumption, for any steady crack of the stiff-tip atomic chain that is at least as fast as the sound speed $c_1$ of the stretched chain ($k_1\le mw^2$) and leaves a wave-free tensile wake; in general $w\le\max\bigl(c_1,\,c_0\sqrt{1-\kp r^2/(k_0\don^2)}\bigr)$. These follow from an exact energy balance valid for any pair potential with a uniformly strained wake,
\begin{equation}
\tfrac12\kp r^2=\sigma(\varepsilon)\varepsilon-W(\varepsilon)-\tfrac12mw^2\varepsilon^2 ,
\label{eq:uniform}
\end{equation}
whose right side, for a crack faster than $c_1$, is largest at $\varepsilon=\don$. The form of the wake is a hypothesis in these statements. The limit holds unchanged when the bonds carry a viscous force $\nu\dot d$, for every $\nu\ge0$; with bond viscosity the steady crack also exists for the harmonic chain at every subsonic speed (Sec.~S7 of the SI). We also prove a version for a wake that is only nearly flat, with an error of second order in the ripple, and for soft glue we prove that the wake is nearly flat with an explicit ripple bound.

\begin{figure}[t]
\includegraphics[width=\columnwidth]{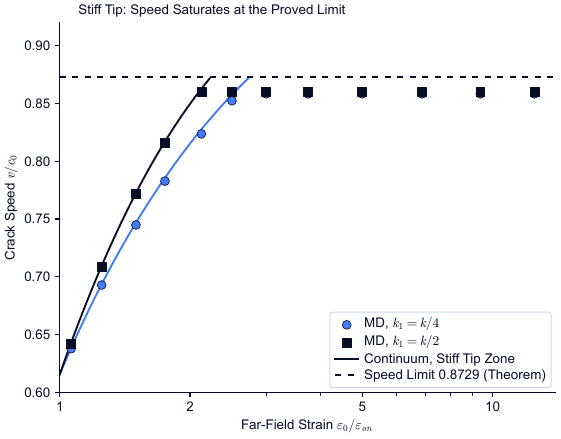}
\caption{Stiff-tip chain, $\kp/k=0.003$: the crack speed in MD saturates below the proved limit of Eq.~\eqref{eq:limit} (dashed, $0.8729\,c_0$), for two values of $k_1$. MD is a numerical check; the limit is a theorem for steady cracks under the stated wake hypothesis.}
\label{fig:sat}
\end{figure}

Figure~\ref{fig:sat} shows the consequence for the atomic chain under increasing load. In MD of the stiff-tip chain the crack speed follows the continuum prediction at low load and then stops growing; the plateau lies just below the limit \eqref{eq:limit}.

\subsection{A supersonic steady crack exists}

At the saturated state bonds behind the tip are stretched beyond $\don$: the force law switches branch at a point $\etas$ that is part of the solution. The profile equation then changes type at two points, the tip and $\etas$, and we solve it with a two-point construction.
Related piecewise-linear discrete problems with a moving switch point have been treated by transform methods \cite{TruskinovskyVainchtein2005}.

We first prove existence at fixed parameters by a computer-assisted argument. Take the supersonic case of Ref.~\cite{Buehler2008}, Sec.~6.4: a stiffness that drops by 75\% beyond $\don$, and $\kp/k_0=0.1$. In units $m=k_0=\don=1$: $k_1=1/4$, $\kp=1/10$, so that $c_0=1$ and the sound speed of the stretched chain is $c_1=1/2$.

\begin{theorem}[Supersonic crack]\label{thm:super}
Let $k_0=\don=m=1$, $k_1=1/4$, $\kp=1/10$, with the bilinear law \eqref{eq:bilinear}. \emph{(i)} At the speed $w=19/20$ (Mach~1.9 with respect to $c_1$) there are $U$ and $\etas$ such that $u_n(t)=U(n-wt)$ solves Newton's equations \eqref{eq:newton} with the glue acting exactly for $\eta>0$; the bond stretch $U(\eta+1)-U(\eta)$ is at most $\don$ for $\eta>\etas$ and at least $\don$ for $\eta<\etas$, with $-2.2118928<\etas<-2.2118927$; $|U(\eta)|\le250\,(3/5)^{\lceil\eta\rceil}$; and $-0.5041008<U(0)<-0.5041006$. \emph{(ii)} At the speed $w=0.9341185$ (Mach~1.868237) the same holds with $-1.8730258<\etas<-1.8730257$ and $0.6500001<-U(0)<0.6500002$. \emph{(iii)} For every speed $w$ with $0.934066\le w\le0.934150$ (Mach~1.86813 to 1.86830) the same holds with $-1.8736<\etas<-1.8721$ and $0.64971<-U(0)<0.65048$.
\end{theorem}

The certificates of Theorem~\ref{thm:super} are tied to fixed numbers. A second, analytic proof covers a range of speeds and every scale of the material.

\begin{theorem}[Supersonic crack on a speed range]\label{thm:range}
Let $k_0>0$, $\don>0$, $k_1=k_0/4$, $\kp=k_0/10$, with the bilinear law \eqref{eq:bilinear}, and let $m$ and $w$ satisfy $0.9745\le w\sqrt{m/k_0}\le0.9775$ (Mach~1.949 to 1.955 with respect to $c_1$). Then there are $U$ and $\etas$ such that $u_n(t)=U(n-wt)$ solves Newton's equations \eqref{eq:newton} with the glue acting exactly for $\eta>0$, with $\etas\le-2$, and the bond stretch $U(\eta+1)-U(\eta)$ is at most $\don$ for $\eta\ge\etas$ and at least $\don$ for $\eta<\etas$. The glue is admissible: $U(0)<0$ and $|U(\eta)|<-U(0)$ for every $\eta>0$, so every glue spring ahead of the tip is stretched less than the tip spring and the springs snap in order.
\end{theorem}

The proof of Theorem~\ref{thm:range} uses no certificate of the dynamics. The tip region is treated as the harmonic crack of Sec.~\ref{sec:harmonic}, whose Wiener--Hopf factors are bounded by explicit constants at every speed of the range; the switch point is found by the intermediate value theorem between two trial positions placed by the phase of the wave that the tip radiates into the stiff zone; and the sign conditions follow from bounds on the stretch of each bond (Sec.~S6 of the SI). Admissibility of the glue follows from the same construction: ahead of the tip the solution is a multiple of the harmonic crack plus a small rest, and explicit bounds on both place every glue spring below the tip stretch. Theorem~\ref{thm:range} is therefore a complete steady solution of the chain with snapping springs. The numbers that enter, such as the roots of the dispersion relations, are enclosed by rational inequalities proved in Lean on three pieces of width $0.001$ in $w/c_0$. Theorem~\ref{thm:range} fixes the speed; by Eq.~\eqref{eq:law} the breaking stretch $r=-U(0)$ is about $0.26\,\don$ at the slow end and $0.23\,\don$ at the fast end of the range.

The speed is prescribed and the breaking stretch $r=-U(0)$ of the glue is an output. In case (ii) it is $0.65\,\don$ to within $2\times10^{-7}$, the value of the supersonic MD run of Fig.~6.20 of Ref.~\cite{Buehler2008} ($r_{\mathrm{on}}=1.124$, reported there as Mach~1.85; our MD at these values gives Mach~1.867, Fig.~S3 of the SI). The interval (iii) straddles that value: we prove a crack with $-U(0)>0.65040$ at its slow end and one with $-U(0)<0.64979$ at its fast end, and likewise $>0.65002$ at $w=0.9341150$ and $<0.64998$ at $w=0.9341220$. The stiff zone behind the tip is about two atomic spacings long. The crack outruns every wave of the stretched chain behind it, so the wake carries no wave; its strain is fixed by Eq.~\eqref{eq:uniform}, $\kp r^2=(k_0-k_1)\don^2-(mw^2-k_1)\varepsilon^2$, which gives $\varepsilon=1.067\,\don$ at $r=0.65\,\don$, the value seen in MD.

\begin{figure*}[t]
\includegraphics[width=0.9\textwidth]{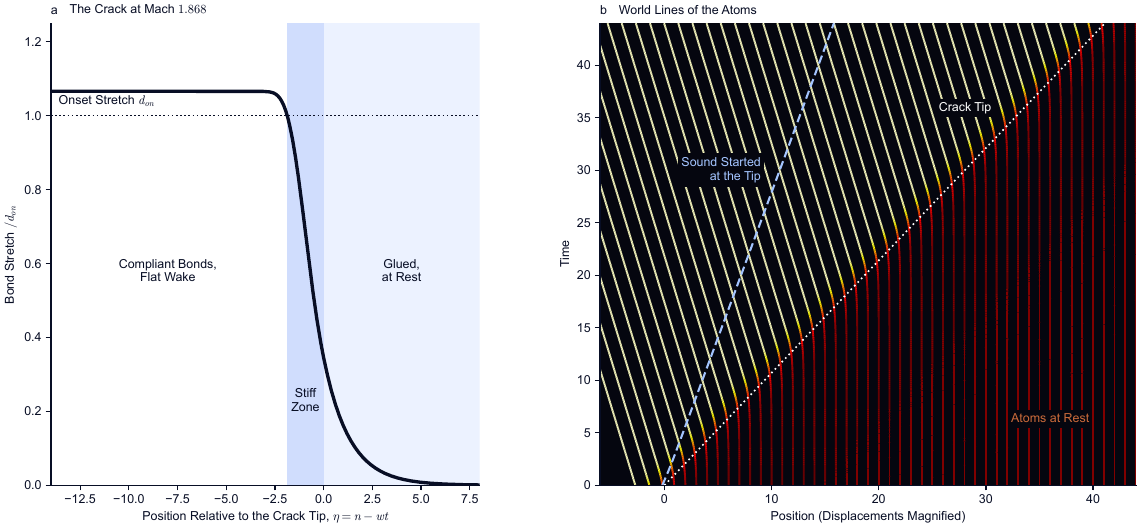}
\caption{The supersonic crack at the speed of Theorem~\ref{thm:super}(ii), Mach~1.868; no simulation data. The profile is the numerical solution of the steady equations at the speed and switch point of the theorem; it reproduces the proved breaking stretch $0.65\,\don$. (a) Bond stretch against position relative to the tip: glued chain at rest ahead, stiff zone of about two bonds, flat wake at $1.066\,\don$ on the compliant branch. (b) World lines of the atoms, colored by bond stretch (displacements magnified). Dotted: crack tip. Dashed: a sound signal started at the tip in the stretched chain.}
\label{fig:world}
\end{figure*}

Figure~\ref{fig:world} shows the steady profile of this supersonic crack. The bond stretch falls from the flat wake through the short stiff zone to zero in the glued chain, wave-free on both sides. In the world lines of the atoms each atom rests until the tip arrives and is then carried away at constant velocity, and a sound signal started at the tip in the stretched chain falls behind the crack.

Theorems~\ref{thm:super} and \ref{thm:range} are stated for the stiffness ratios $k_1/k_0=1/4$ and $\kp/k_0=1/10$ of the supersonic case of Ref.~\cite{Buehler2008}. The certificates resolve the speed law to seven digits near Mach~1.868, and the analytic proof covers a whole range of speeds for every $k_0$, $\don$, and $m$. Its trial positions are fixed by the phase of the radiated wave, so the same construction extends piece by piece to further speeds.

\emph{Method.} The proof works in the time domain (Sec.~S6 of the SI). In the frame of the tip, one period $T=1/w$ of the atomic chain with a prescribed switch time $\tau$ of one bond, followed by a shift by one atom, is an affine map on sequences. Because every wave of the glued chain ahead is slower than the crack, this map contracts in a weighted maximum norm; its fixed point is a periodic orbit, which is a steady crack if the switching bond reaches $\don$ exactly at $\tau$ and every other bond is on the assumed side of $\don$. The first condition is met by the intermediate value theorem on a bracket of switch times; the second by enclosures of the orbit. The contraction and the enclosures are inequalities between explicit integer tables, checked by the Lean kernel itself. No floating-point result and no external solver is trusted.

\begin{figure}[!htb]
\includegraphics[width=\columnwidth]{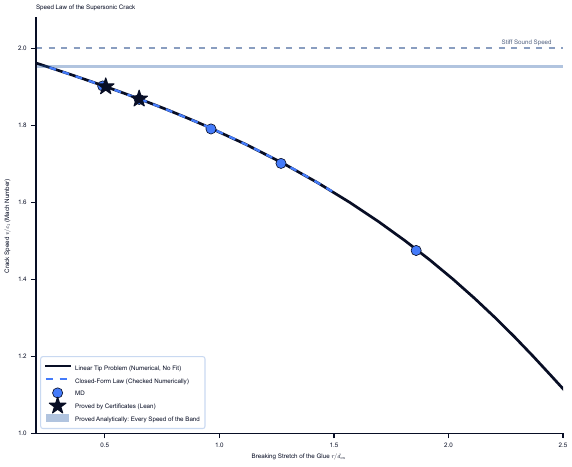}
\caption{Supersonic crack of the stiff-tip atomic chain ($k_1=k_0/4$, $\kp=k_0/10$): Mach number $w/c_1$, with $c_1$ the sound speed of the stretched chain, against the breaking stretch of the glue. Line: numerical solution of the linear tip problem, no fitted parameter. Dashed: closed-form law, Eq.~\eqref{eq:law}. Circles: MD. Stars: existence proved by certificates, Theorem~\ref{thm:super}(i) and (ii); the star at $r/\don=0.65$ also marks the interval of Theorem~\ref{thm:super}(iii), which is narrower than the symbol. Shaded band: existence proved analytically at every speed from Mach~1.949 to 1.955, Theorem~\ref{thm:range}.}
\label{fig:law}
\end{figure}

Figure~\ref{fig:law} places the proved statements on the speed law of the supersonic crack obtained numerically from the linear tip problem and from MD. The speed depends on $r/\don$ alone and tends to the stiff sound speed as $r/\don\to0$. This is the saturation of Fig.~\ref{fig:sat} in its supersonic form. The marked points and the band are theorems; the curve is numerical.

\emph{A closed-form speed law from three balances.} A closed formula reproduces the computed speed curve of Fig.~\ref{fig:law}; the theorems cover the marked points. In units $k_0=m=\don=1$, let $b=w^2$, $c=1-k_1$, $q=b-k_1$, and $g=(\zeta_1/\xi_1)^2(1-b)$ with $\xi_1$, $\zeta_1$ from Eqs.~\eqref{eq:xi1} and \eqref{eq:zeta1}. The wake strain $X=\varepsilon/\don$ is the root above $1$ of
\begin{equation}
(q^2+gq)X^2-2cqX+c^2-gc=0,
\label{eq:law}
\end{equation}
and then $\kp r^2=c-qX^2$. The ingredients are the resistance of Theorem~\ref{thm:R} applied to the stiff zone at the tip, a momentum balance between the stiff zone and the wake, and the energy balance \eqref{eq:uniform}. The last two are exact; the first treats the tip as a harmonic crack and neglects the evanescent coupling between the tip and the switch point. Equation~\eqref{eq:law} agrees with the numerical solution to five digits from Mach~1.63 to 1.93, and it differs from the proved enclosures of Theorem~\ref{thm:super} by about $10^{-6}$ ($r/\don=0.6500012$ against $0.6500001$ to $0.6500002$ at Mach~1.868237; $0.5041006$ against $0.5041007$ at Mach~1.9). The residual of order $10^{-6}$ measures the evanescent coupling between the tip and the switch point.

\section{Transient crack growth and arrest}\label{sec:transient}

The steady theory is complemented by results on transient cracks. For the finite chain with irreversibly snapping springs and arbitrary loads, started from any state, we prove the energy account through any number of snapping events, and from it two bounds. Without loading at most $E(0)/\Gamma$ springs ever snap. Under constant forces the crack cannot arrest in a configuration whose static equilibrium overstretches an intact spring, and the waiting time to the next snap is bounded explicitly. For the continuum model the question is closed: Hellan's field started at rest moves at the steady speed \eqref{eq:speed} from the first instant. For a strongly damped, uniformly loaded, time-stepped chain we prove that the crack started at rest never arrests and that its tip reaches a definite average speed. For the undamped Newtonian atomic chain, MD shows a fast, smooth approach to the steady crack, within 1\% of the steady speed after 30 to 450 bonds depending on $\kp/k$ (Sec.~S8 of the SI).

\section{Materials and methods}\label{sec:lean}

\subsection{Formal verification}

\begin{figure*}[t]
\centering
\includegraphics[width=0.81\textwidth]{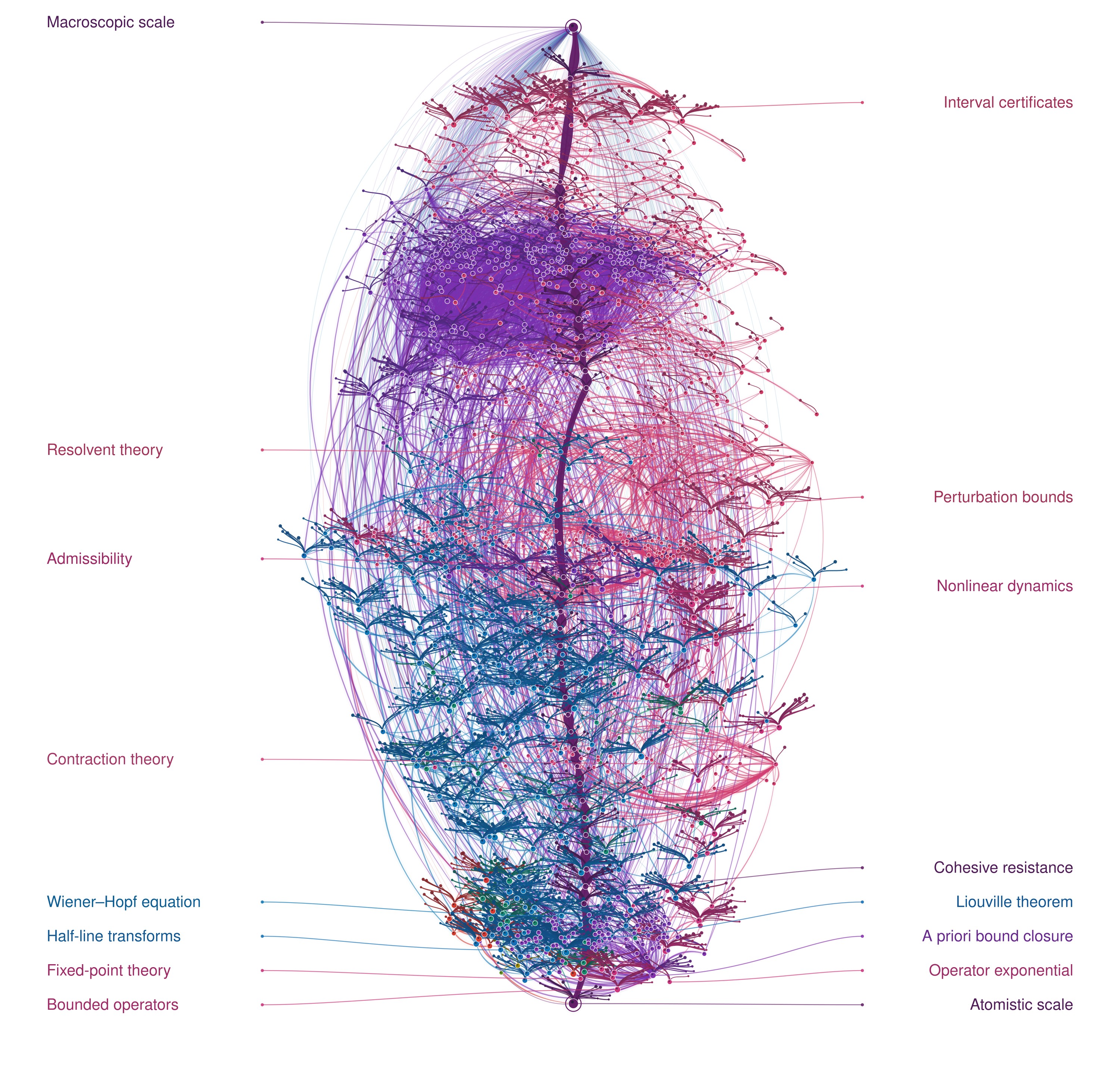}
\caption{The Lean library as drawn by the visualization suite in the repository: 1063 modules, 3074 imports among them, and 4118 named theorems and lemmas drawn as short branches of their modules. Bottom node: the module that defines the pair potential (atomistic scale); top node: the whole library, ending in the supersonic theorems (macroscopic scale). The dark central path is an actual chain of imports from the potential to the speed-range results. Colors and labels mark groups of modules by subject; the vertical position is the rank in the import order. The graph shows which files each module builds on.}
\label{fig:graph}
\end{figure*}

The library is written in Lean~4 (v4.36.0) with Mathlib (v4.36.0) \cite{Lean4,Mathlib}. At the time of writing it has 4489 theorems, none of which uses \lean{sorry}. Every theorem was checked with \texttt{\#print axioms} to depend only on \lean{propext}, \lean{Classical.choice}, and \lean{Quot.sound}, the three standard axioms of Lean's classical mathematics. The command \lean{bash scripts/check_build.sh} rebuilds the library and repeats these checks; the SI lists the modeling assumptions separately from the theorems, maps every statement of this paper to its Lean theorem and source line (Table~S1), restates the principal theorems with all hypotheses, and quotes their Lean statements. The headline theorems are collected in the file \lean{LatticeFracture/Main.lean}. Figure~\ref{fig:graph} shows the structure of the library, from the pair potential to the supersonic crack. The formal proofs establish each conclusion from its stated hypotheses; MD of the same chain tests the model and selects among the proved solutions the one that a loaded chain reaches.

\subsection{AI-assisted development}

The Lean development, the computer-assisted certificates and their generators, the numerical and MD scripts, and the first draft of the manuscript were produced by AI agents (Claude Fable 5.2 and Claude Opus 5.5, Anthropic) working under the direction of the author. The agents proposed proof strategies, wrote the Lean code and the certificate generators, ran the simulations and numerical checks, and drafted the text. The author set the scope and the standard of proof (no unproved step, no added axiom, no continuum result as a hypothesis of an atomistic theorem), chose among proof routes, and reviewed the results. The correctness of every theorem rests on the Lean kernel; the build check above reproduces the verification independently.

\subsection{Molecular dynamics}

MD of the same chains, with velocity Verlet integration and undamped fracture runs on chains of up to 20\,000 atoms, serves as an independent numerical check of the model; the procedure and parameters follow Ref.~\cite{Buehler2008} and are given in Sec.~S8 of the SI.

\subsection{Data availability}
The Lean~4 sources (Lean v4.36.0, Mathlib v4.36.0), the certificate generators, and the MD scripts are available at \url{https://github.com/lamm-mit/multiscale-fracture-lean}.
The library builds with \texttt{lake build}.

\section{Discussion and outlook}\label{sec:discussion}

Every theory of fracture so far has started from an assumption about when a crack grows. Griffith assumed that a crack grows when the elastic energy it releases pays for the new surface \cite{Griffith1921}. Irwin restated this as a critical stress at the crack tip \cite{Irwin1957}, Barenblatt replaced the infinitely sharp tip by forces that hold the crack faces together \cite{Barenblatt1962}, and Rice showed that the energy flowing into the tip can be computed far away from it \cite{Rice1968}. Yoffe, Freund and Broberg added inertia and found that a tensile crack cannot run faster than the Rayleigh wave speed \cite{Yoffe1951,Freund1990,Broberg1999}, while shear cracks can move faster than shear waves \cite{Burridge1973,Rosakis1999}. In all of these theories the fracture criterion, a critical energy or stress, is measured and put in by hand. Atomistic models brought in the discreteness of matter: a crack can be trapped by the atomic structure \cite{Thomson1971}, a crack tip can either cleave or emit dislocations \cite{RiceThomson1974}, and cracks in discrete systems can be solved exactly in special cases \cite{Slepyan1981,Slepyan2002,MarderGross1995,KesslerLevine1999,FinebergMarder1999}. Gao proposed that the speed of a crack is set by the stiffness of the material right at the tip \cite{Gao1996}, and large-scale molecular dynamics by Gao and co-workers showed cracks running faster than the sound speed when the material stiffens near the tip \cite{AbrahamGao2000,GaoHuangAbraham2001,HuangGao2001,BuehlerAbrahamGao2003,BuehlerGao2006}. Our own work identified hyperelasticity at the crack tip as the governing factor, with a characteristic length scale over which it controls the crack speed \cite{BuehlerAbrahamGao2003,BuehlerGao2006}, studied the stress and strain fields near fast cracks in harmonic crystals \cite{BuehlerGaoHuang2004}, and showed with reactive force fields that the chemistry of bond breaking sets threshold crack speeds in silicon \cite{BuehlerVanDuinGoddard2006,BuehlerTang2007}; the chain studied here was introduced as the simplest model of supersonic fracture \cite{BuehlerThesis,Buehler2008}. This evidence came from simulations and from continuum models with an assumed criterion. Here, the fracture criterion, its atomistic correction and supersonic crack motion all follow from the interatomic potential and Newton's equations, and a computer checks every step.

Within this model the fracture criterion of continuum mechanics is a consequence of the equations of motion. The condition $G=\Gamma$ is a first integral of the equations of the bonded zone (Proposition~\ref{prop:cohesive}), and the atomistic correction to it is exactly the energy carried away by the waves radiated from the tip; for the harmonic chain this correction has the closed form of Theorem~\ref{thm:R}. The view that crack dynamics is controlled by the elastic properties near the tip rather than by those of the far field \cite{Gao1996,BuehlerAbrahamGao2003,BuehlerThesis} takes the form of theorems for the stiff-tip chain: its steady crack is bounded by the sound speed of the stiff material at the tip, reduced by a factor that depends only on the glue [Eq.~\eqref{eq:limit}], and it can propagate faster than the sound speed of the stretched material behind it. For the supersonic crack whose bonds pass the onset stretch, the regime reached in MD at high load, existence is established by two independent arguments: a computer-assisted proof in which every arithmetic step is checked by the Lean kernel, and an analytic proof in which the tip region is treated as the harmonic crack and the switch point is located as the root of a single scalar equation, fixed by the phase of the wave radiated from the tip.

Formalization also yielded new physical insight, beyond the confirmation of known results. It distinguishes two fracture criteria for the bar with a compliant tip, $G=\Gamma$ and $G=\Gamma+D(v)$, and shows that Eq.~(6.57) of Ref.~\cite{Buehler2008} holds exactly only for a linear far field. The speed limit \eqref{eq:limit} was first observed as a plateau in our molecular dynamics simulations and then proved. Simulation and formal proof thus work together: simulations suggest hypotheses, and proofs confirm or correct them. The theorems confirm the supersonic cracks found in our molecular dynamics simulations two decades ago \cite{BuehlerThesis,Buehler2008}; those simulations lie on the speed law of Fig.~\ref{fig:law} within a few percent, and intuition from molecular dynamics has become mathematical certainty.

The approach can be extended in several directions. In one dimension, the next steps are supersonic existence over the full supersonic range of speeds and for general stiffness ratios, and convergence from rest for the undamped chain. The definitions were written with this in mind: a new pair potential enters the static and Cauchy--Born results through its force law alone, and the scalar structure of the problem carries over to mode~III fracture of a two-dimensional crystal, then to modes~I and~II, and from there to many other multiscale phenomena in which a small region of nonlinear, discrete physics controls the response of a large body, such as dislocation nucleation at crack tips, phase boundaries and the failure of hierarchical biological materials. This work provides the first machine-checked derivation of dynamic fracture from an interatomic potential.

Biological materials are a natural next target for this approach, since their mechanics is governed by interactions across many scales. Bone, tendon, silk and nacre are built hierarchically from a few molecular building blocks, and their toughness rests on mechanisms that act at specific scales, such as flaw tolerance at the nanoscale \cite{GaoJiBuehlerYao2004} and the transfer of load from collagen molecules to fibrils and tissue \cite{TangBuehlerMoran2009}. Each of these mechanisms is a link between scales of the kind treated here: a statement about an atomistic or molecular model that sets a property of the larger structure. The same approach carries over: the interaction laws of the building blocks enter as definitions, and the strength, toughness or crack speed of the assembly follow as theorems. This complements the surrogate and AI-based models used to design bio-inspired composites and nanocomposites \cite{DimasBuehler2014,YuQinBuehler2019}. Those models explore vast design spaces quickly; verified theorems fix the physical laws and limits within which the designs operate, and provide exact reference solutions against which surrogate models are trained and tested.

Multiscale science has always been built on chains of reasoning that connect scales: from the interatomic potential to an elastic constant, from an elastic constant to a fracture criterion, from a fracture criterion to the strength of a structure. Each link is usually established in a different community, with different tools, and the assumptions made at one scale are rarely checked against the theory at the next. A formal, exact and closed mathematical approach makes every link explicit and checks that the chain is unbroken. Until recently this was impractical for problems of the size treated here, because formal proofs are long and require expert effort at every step, and, as the present work shows, the proofs reach a complexity and length that often exceed what a human can master in all details. AI agents change this: working under human direction, they explore the physics with simulations, propose conjectures, find proof strategies, and write and repair thousands of formal statements, while the proof checker guarantees that nothing incorrect enters the result \cite{FormalGen}. This builds on our earlier work on multi-agent AI systems for mechanics and scientific discovery \cite{NiBuehler2024,SciAgents2025,FormalGen}, and adds a decisive element: the output is a theorem. A theorem is a universally quantified statement: it holds for every parameter value in its stated range and every material scale, with no approximation, discretization or round-off error, and it can be composed with other theorems to build longer chains of reasoning whose conclusions are as certain as their parts, so that the same framework can be extended to fracture in two and three dimensions, to other complex materials and physical phenomena, and even to biological systems. For engineering this means a guarantee: the result covers every case in the range, including all the cases that were never simulated, and it is a fixed point that designs, codes and further theory can build on. We expect that the combination of physical intuition, simulation, AI agents and formal verification will become a standard way to build and test multiscale theories, and that libraries of verified results, shared and extended by the community, will allow new theories, taking advantage of formal methods and the compositionality of verified results, to start from established ground rather than from scratch.

\section*{Author contributions}
M.J.B. conceived and led the study, developed the methodology, directed the AI agents, conducted the computational work and primary analysis, interpreted the results, and drafted the manuscript.

\section*{Acknowledgments}
Part of this work was supported by the U.S. Department of Energy, Office of Science, Office of Advanced Scientific Computing Research and Office of Basic Energy Sciences, Scientific Discovery through Advanced Computing (SciDAC) program under the FORUM-AI project. Support was provided by DARPA-DSO (Scaling knowledge graphs for discovery policy and overcoming G\"odelian boundaries, and MATHBAC).

%

\clearpage
\onecolumngrid
\clearpage\thispagestyle{empty}
\vspace*{-\dimexpr1in+\voffset+\topmargin+\headheight+\headsep+\topskip\relax}
\noindent\makebox[0pt][l]{\hspace*{-\dimexpr1in+\hoffset+\oddsidemargin\relax}\raisebox{\dimexpr-\paperheight+12pt\relax}[0pt][0pt]{\includegraphics[page=1,width=\paperwidth,height=\paperheight]{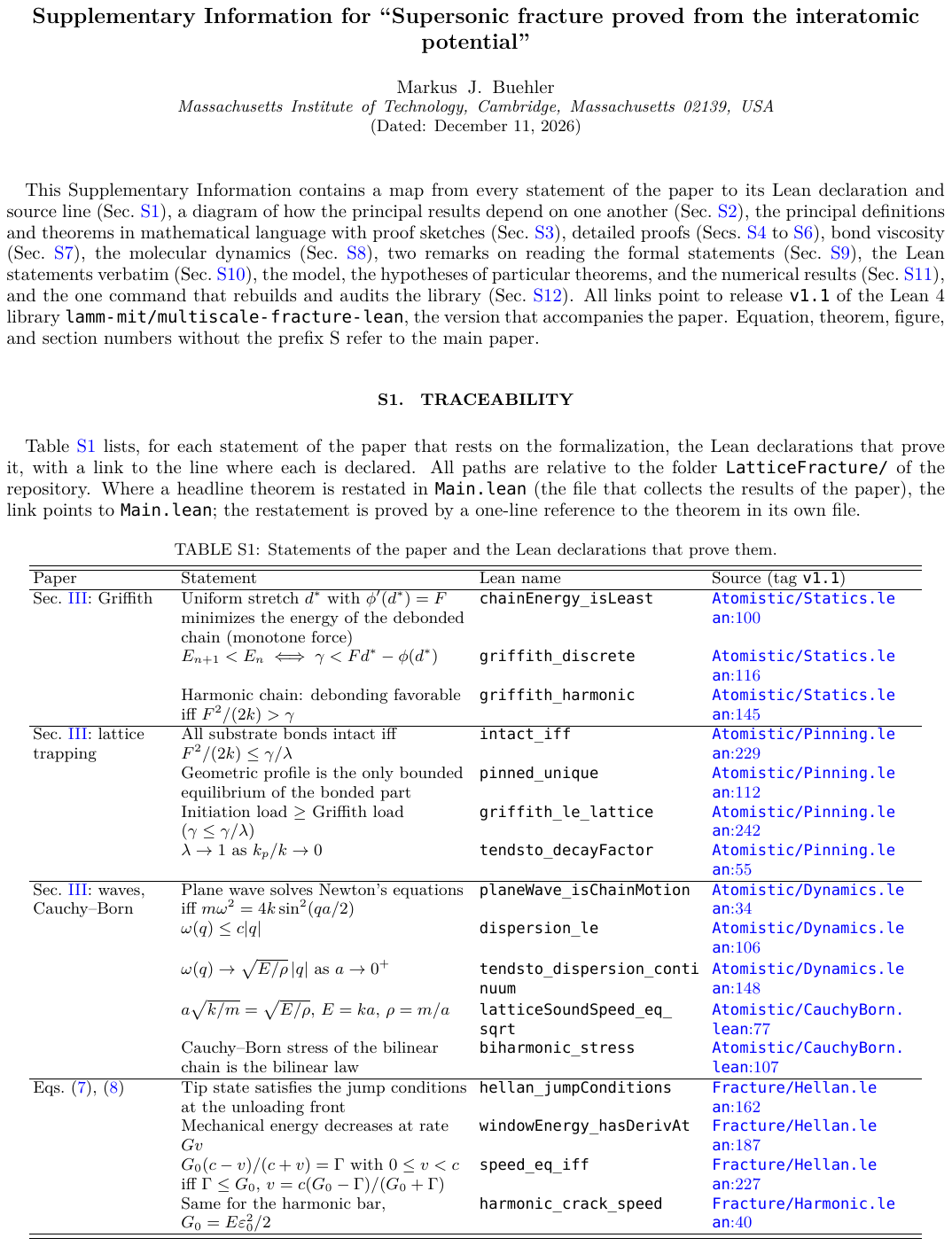}}}
\clearpage\thispagestyle{empty}
\vspace*{-\dimexpr1in+\voffset+\topmargin+\headheight+\headsep+\topskip\relax}
\noindent\makebox[0pt][l]{\hspace*{-\dimexpr1in+\hoffset+\oddsidemargin\relax}\raisebox{\dimexpr-\paperheight+12pt\relax}[0pt][0pt]{\includegraphics[page=2,width=\paperwidth,height=\paperheight]{SI.pdf}}}
\clearpage\thispagestyle{empty}
\vspace*{-\dimexpr1in+\voffset+\topmargin+\headheight+\headsep+\topskip\relax}
\noindent\makebox[0pt][l]{\hspace*{-\dimexpr1in+\hoffset+\oddsidemargin\relax}\raisebox{\dimexpr-\paperheight+12pt\relax}[0pt][0pt]{\includegraphics[page=3,width=\paperwidth,height=\paperheight]{SI.pdf}}}
\clearpage\thispagestyle{empty}
\vspace*{-\dimexpr1in+\voffset+\topmargin+\headheight+\headsep+\topskip\relax}
\noindent\makebox[0pt][l]{\hspace*{-\dimexpr1in+\hoffset+\oddsidemargin\relax}\raisebox{\dimexpr-\paperheight+12pt\relax}[0pt][0pt]{\includegraphics[page=4,width=\paperwidth,height=\paperheight]{SI.pdf}}}
\clearpage\thispagestyle{empty}
\vspace*{-\dimexpr1in+\voffset+\topmargin+\headheight+\headsep+\topskip\relax}
\noindent\makebox[0pt][l]{\hspace*{-\dimexpr1in+\hoffset+\oddsidemargin\relax}\raisebox{\dimexpr-\paperheight+12pt\relax}[0pt][0pt]{\includegraphics[page=5,width=\paperwidth,height=\paperheight]{SI.pdf}}}
\clearpage\thispagestyle{empty}
\vspace*{-\dimexpr1in+\voffset+\topmargin+\headheight+\headsep+\topskip\relax}
\noindent\makebox[0pt][l]{\hspace*{-\dimexpr1in+\hoffset+\oddsidemargin\relax}\raisebox{\dimexpr-\paperheight+12pt\relax}[0pt][0pt]{\includegraphics[page=6,width=\paperwidth,height=\paperheight]{SI.pdf}}}
\clearpage\thispagestyle{empty}
\vspace*{-\dimexpr1in+\voffset+\topmargin+\headheight+\headsep+\topskip\relax}
\noindent\makebox[0pt][l]{\hspace*{-\dimexpr1in+\hoffset+\oddsidemargin\relax}\raisebox{\dimexpr-\paperheight+12pt\relax}[0pt][0pt]{\includegraphics[page=7,width=\paperwidth,height=\paperheight]{SI.pdf}}}
\clearpage\thispagestyle{empty}
\vspace*{-\dimexpr1in+\voffset+\topmargin+\headheight+\headsep+\topskip\relax}
\noindent\makebox[0pt][l]{\hspace*{-\dimexpr1in+\hoffset+\oddsidemargin\relax}\raisebox{\dimexpr-\paperheight+12pt\relax}[0pt][0pt]{\includegraphics[page=8,width=\paperwidth,height=\paperheight]{SI.pdf}}}
\clearpage\thispagestyle{empty}
\vspace*{-\dimexpr1in+\voffset+\topmargin+\headheight+\headsep+\topskip\relax}
\noindent\makebox[0pt][l]{\hspace*{-\dimexpr1in+\hoffset+\oddsidemargin\relax}\raisebox{\dimexpr-\paperheight+12pt\relax}[0pt][0pt]{\includegraphics[page=9,width=\paperwidth,height=\paperheight]{SI.pdf}}}
\clearpage\thispagestyle{empty}
\vspace*{-\dimexpr1in+\voffset+\topmargin+\headheight+\headsep+\topskip\relax}
\noindent\makebox[0pt][l]{\hspace*{-\dimexpr1in+\hoffset+\oddsidemargin\relax}\raisebox{\dimexpr-\paperheight+12pt\relax}[0pt][0pt]{\includegraphics[page=10,width=\paperwidth,height=\paperheight]{SI.pdf}}}
\clearpage\thispagestyle{empty}
\vspace*{-\dimexpr1in+\voffset+\topmargin+\headheight+\headsep+\topskip\relax}
\noindent\makebox[0pt][l]{\hspace*{-\dimexpr1in+\hoffset+\oddsidemargin\relax}\raisebox{\dimexpr-\paperheight+12pt\relax}[0pt][0pt]{\includegraphics[page=11,width=\paperwidth,height=\paperheight]{SI.pdf}}}
\clearpage\thispagestyle{empty}
\vspace*{-\dimexpr1in+\voffset+\topmargin+\headheight+\headsep+\topskip\relax}
\noindent\makebox[0pt][l]{\hspace*{-\dimexpr1in+\hoffset+\oddsidemargin\relax}\raisebox{\dimexpr-\paperheight+12pt\relax}[0pt][0pt]{\includegraphics[page=12,width=\paperwidth,height=\paperheight]{SI.pdf}}}
\clearpage\thispagestyle{empty}
\vspace*{-\dimexpr1in+\voffset+\topmargin+\headheight+\headsep+\topskip\relax}
\noindent\makebox[0pt][l]{\hspace*{-\dimexpr1in+\hoffset+\oddsidemargin\relax}\raisebox{\dimexpr-\paperheight+12pt\relax}[0pt][0pt]{\includegraphics[page=13,width=\paperwidth,height=\paperheight]{SI.pdf}}}
\clearpage\thispagestyle{empty}
\vspace*{-\dimexpr1in+\voffset+\topmargin+\headheight+\headsep+\topskip\relax}
\noindent\makebox[0pt][l]{\hspace*{-\dimexpr1in+\hoffset+\oddsidemargin\relax}\raisebox{\dimexpr-\paperheight+12pt\relax}[0pt][0pt]{\includegraphics[page=14,width=\paperwidth,height=\paperheight]{SI.pdf}}}
\clearpage\thispagestyle{empty}
\vspace*{-\dimexpr1in+\voffset+\topmargin+\headheight+\headsep+\topskip\relax}
\noindent\makebox[0pt][l]{\hspace*{-\dimexpr1in+\hoffset+\oddsidemargin\relax}\raisebox{\dimexpr-\paperheight+12pt\relax}[0pt][0pt]{\includegraphics[page=15,width=\paperwidth,height=\paperheight]{SI.pdf}}}
\clearpage\thispagestyle{empty}
\vspace*{-\dimexpr1in+\voffset+\topmargin+\headheight+\headsep+\topskip\relax}
\noindent\makebox[0pt][l]{\hspace*{-\dimexpr1in+\hoffset+\oddsidemargin\relax}\raisebox{\dimexpr-\paperheight+12pt\relax}[0pt][0pt]{\includegraphics[page=16,width=\paperwidth,height=\paperheight]{SI.pdf}}}
\clearpage\thispagestyle{empty}
\vspace*{-\dimexpr1in+\voffset+\topmargin+\headheight+\headsep+\topskip\relax}
\noindent\makebox[0pt][l]{\hspace*{-\dimexpr1in+\hoffset+\oddsidemargin\relax}\raisebox{\dimexpr-\paperheight+12pt\relax}[0pt][0pt]{\includegraphics[page=17,width=\paperwidth,height=\paperheight]{SI.pdf}}}
\clearpage\thispagestyle{empty}
\vspace*{-\dimexpr1in+\voffset+\topmargin+\headheight+\headsep+\topskip\relax}
\noindent\makebox[0pt][l]{\hspace*{-\dimexpr1in+\hoffset+\oddsidemargin\relax}\raisebox{\dimexpr-\paperheight+12pt\relax}[0pt][0pt]{\includegraphics[page=18,width=\paperwidth,height=\paperheight]{SI.pdf}}}
\clearpage

\begin{thebibliography}{52}%
\makeatletter
\providecommand \@ifxundefined [1]{%
 \@ifx{#1\undefined}
}%
\providecommand \@ifnum [1]{%
 \ifnum #1\expandafter \@firstoftwo
 \else \expandafter \@secondoftwo
 \fi
}%
\providecommand \@ifx [1]{%
 \ifx #1\expandafter \@firstoftwo
 \else \expandafter \@secondoftwo
 \fi
}%
\providecommand \natexlab [1]{#1}%
\providecommand \enquote  [1]{``#1''}%
\providecommand \bibnamefont  [1]{#1}%
\providecommand \bibfnamefont [1]{#1}%
\providecommand \citenamefont [1]{#1}%
\providecommand \href@noop [0]{\@secondoftwo}%
\providecommand \href [0]{\begingroup \@sanitize@url \@href}%
\providecommand \@href[1]{\@@startlink{#1}\@@href}%
\providecommand \@@href[1]{\endgroup#1\@@endlink}%
\providecommand \@sanitize@url [0]{\catcode `\\12\catcode `\$12\catcode
  `\&12\catcode `\#12\catcode `\^12\catcode `\_12\catcode `\%12\relax}%
\providecommand \@@startlink[1]{}%
\providecommand \@@endlink[0]{}%
\providecommand \url  [0]{\begingroup\@sanitize@url \@url }%
\providecommand \@url [1]{\endgroup\@href {#1}{\urlprefix }}%
\providecommand \urlprefix  [0]{URL }%
\providecommand \Eprint [0]{\href }%
\providecommand \doibase [0]{https://doi.org/}%
\providecommand \selectlanguage [0]{\@gobble}%
\providecommand \bibinfo  [0]{\@secondoftwo}%
\providecommand \bibfield  [0]{\@secondoftwo}%
\providecommand \translation [1]{[#1]}%
\providecommand \BibitemOpen [0]{}%
\providecommand \bibitemStop [0]{}%
\providecommand \bibitemNoStop [0]{.\EOS\space}%
\providecommand \EOS [0]{\spacefactor3000\relax}%
\providecommand \BibitemShut  [1]{\csname bibitem#1\endcsname}%
\let\auto@bib@innerbib\@empty
\bibitem [{\citenamefont {Griffith}(1921)}]{Griffith1921}%
  \BibitemOpen
  \bibfield  {author} {\bibinfo {author} {\bibfnamefont {A.~A.}\ \bibnamefont
  {Griffith}},\ }\bibfield  {title} {\bibinfo {title} {The phenomena of rupture
  and flow in solids},\ }\href@noop {} {\bibfield  {journal} {\bibinfo
  {journal} {Philos. Trans. R. Soc. London, Ser. A}\ }\textbf {\bibinfo
  {volume} {221}},\ \bibinfo {pages} {163} (\bibinfo {year}
  {1921})}\BibitemShut {NoStop}%
\bibitem [{\citenamefont {Irwin}(1957)}]{Irwin1957}%
  \BibitemOpen
  \bibfield  {author} {\bibinfo {author} {\bibfnamefont {G.~R.}\ \bibnamefont
  {Irwin}},\ }\bibfield  {title} {\bibinfo {title} {Analysis of stresses and
  strains near the end of a crack traversing a plate},\ }\href@noop {}
  {\bibfield  {journal} {\bibinfo  {journal} {J. Appl. Mech.}\ }\textbf
  {\bibinfo {volume} {24}},\ \bibinfo {pages} {361} (\bibinfo {year}
  {1957})}\BibitemShut {NoStop}%
\bibitem [{\citenamefont {Rice}(1968)}]{Rice1968}%
  \BibitemOpen
  \bibfield  {author} {\bibinfo {author} {\bibfnamefont {J.~R.}\ \bibnamefont
  {Rice}},\ }\bibfield  {title} {\bibinfo {title} {A path independent integral
  and the approximate analysis of strain concentration by notches and cracks},\
  }\href@noop {} {\bibfield  {journal} {\bibinfo  {journal} {J. Appl. Mech.}\
  }\textbf {\bibinfo {volume} {35}},\ \bibinfo {pages} {379} (\bibinfo {year}
  {1968})}\BibitemShut {NoStop}%
\bibitem [{\citenamefont {Freund}(1990)}]{Freund1990}%
  \BibitemOpen
  \bibfield  {author} {\bibinfo {author} {\bibfnamefont {L.~B.}\ \bibnamefont
  {Freund}},\ }\href@noop {} {\emph {\bibinfo {title} {Dynamic Fracture
  Mechanics}}}\ (\bibinfo  {publisher} {Cambridge University Press},\ \bibinfo
  {address} {Cambridge},\ \bibinfo {year} {1990})\BibitemShut {NoStop}%
\bibitem [{\citenamefont {Broberg}(1999)}]{Broberg1999}%
  \BibitemOpen
  \bibfield  {author} {\bibinfo {author} {\bibfnamefont {K.~B.}\ \bibnamefont
  {Broberg}},\ }\href@noop {} {\emph {\bibinfo {title} {Cracks and Fracture}}}\
  (\bibinfo  {publisher} {Academic Press},\ \bibinfo {address} {San Diego},\
  \bibinfo {year} {1999})\BibitemShut {NoStop}%
\bibitem [{\citenamefont {Gao}(1996)}]{Gao1996}%
  \BibitemOpen
  \bibfield  {author} {\bibinfo {author} {\bibfnamefont {H.}~\bibnamefont
  {Gao}},\ }\bibfield  {title} {\bibinfo {title} {A theory of local limiting
  speed in dynamic fracture},\ }\href@noop {} {\bibfield  {journal} {\bibinfo
  {journal} {J. Mech. Phys. Solids}\ }\textbf {\bibinfo {volume} {44}},\
  \bibinfo {pages} {1453} (\bibinfo {year} {1996})}\BibitemShut {NoStop}%
\bibitem [{\citenamefont {Abraham}\ and\ \citenamefont
  {Gao}(2000)}]{AbrahamGao2000}%
  \BibitemOpen
  \bibfield  {author} {\bibinfo {author} {\bibfnamefont {F.~F.}\ \bibnamefont
  {Abraham}}\ and\ \bibinfo {author} {\bibfnamefont {H.}~\bibnamefont {Gao}},\
  }\bibfield  {title} {\bibinfo {title} {How fast can cracks propagate?},\
  }\href@noop {} {\bibfield  {journal} {\bibinfo  {journal} {Phys. Rev. Lett.}\
  }\textbf {\bibinfo {volume} {84}},\ \bibinfo {pages} {3113} (\bibinfo {year}
  {2000})}\BibitemShut {NoStop}%
\bibitem [{\citenamefont {Gao}\ \emph {et~al.}(2001)\citenamefont {Gao},
  \citenamefont {Huang},\ and\ \citenamefont {Abraham}}]{GaoHuangAbraham2001}%
  \BibitemOpen
  \bibfield  {author} {\bibinfo {author} {\bibfnamefont {H.}~\bibnamefont
  {Gao}}, \bibinfo {author} {\bibfnamefont {Y.}~\bibnamefont {Huang}},\ and\
  \bibinfo {author} {\bibfnamefont {F.~F.}\ \bibnamefont {Abraham}},\
  }\bibfield  {title} {\bibinfo {title} {Continuum and atomistic studies of
  intersonic crack propagation},\ }\href@noop {} {\bibfield  {journal}
  {\bibinfo  {journal} {J. Mech. Phys. Solids}\ }\textbf {\bibinfo {volume}
  {49}},\ \bibinfo {pages} {2113} (\bibinfo {year} {2001})}\BibitemShut
  {NoStop}%
\bibitem [{\citenamefont {Buehler}\ \emph {et~al.}(2003)\citenamefont
  {Buehler}, \citenamefont {Abraham},\ and\ \citenamefont
  {Gao}}]{BuehlerAbrahamGao2003}%
  \BibitemOpen
  \bibfield  {author} {\bibinfo {author} {\bibfnamefont {M.~J.}\ \bibnamefont
  {Buehler}}, \bibinfo {author} {\bibfnamefont {F.~F.}\ \bibnamefont
  {Abraham}},\ and\ \bibinfo {author} {\bibfnamefont {H.}~\bibnamefont {Gao}},\
  }\bibfield  {title} {\bibinfo {title} {Hyperelasticity governs dynamic
  fracture at a critical length scale},\ }\href@noop {} {\bibfield  {journal}
  {\bibinfo  {journal} {Nature}\ }\textbf {\bibinfo {volume} {426}},\ \bibinfo
  {pages} {141} (\bibinfo {year} {2003})}\BibitemShut {NoStop}%
\bibitem [{\citenamefont {Buehler}\ and\ \citenamefont
  {Gao}(2006)}]{BuehlerGao2006}%
  \BibitemOpen
  \bibfield  {author} {\bibinfo {author} {\bibfnamefont {M.~J.}\ \bibnamefont
  {Buehler}}\ and\ \bibinfo {author} {\bibfnamefont {H.}~\bibnamefont {Gao}},\
  }\bibfield  {title} {\bibinfo {title} {Dynamical fracture instabilities due
  to local hyperelasticity at crack tips},\ }\href@noop {} {\bibfield
  {journal} {\bibinfo  {journal} {Nature}\ }\textbf {\bibinfo {volume} {439}},\
  \bibinfo {pages} {307} (\bibinfo {year} {2006})}\BibitemShut {NoStop}%
\bibitem [{\citenamefont {Rosakis}\ \emph {et~al.}(1999)\citenamefont
  {Rosakis}, \citenamefont {Samudrala},\ and\ \citenamefont
  {Coker}}]{Rosakis1999}%
  \BibitemOpen
  \bibfield  {author} {\bibinfo {author} {\bibfnamefont {A.~J.}\ \bibnamefont
  {Rosakis}}, \bibinfo {author} {\bibfnamefont {O.}~\bibnamefont {Samudrala}},\
  and\ \bibinfo {author} {\bibfnamefont {D.}~\bibnamefont {Coker}},\ }\bibfield
   {title} {\bibinfo {title} {Cracks faster than the shear wave speed},\
  }\href@noop {} {\bibfield  {journal} {\bibinfo  {journal} {Science}\ }\textbf
  {\bibinfo {volume} {284}},\ \bibinfo {pages} {1337} (\bibinfo {year}
  {1999})}\BibitemShut {NoStop}%
\bibitem [{\citenamefont {Petersan}\ \emph {et~al.}(2004)\citenamefont
  {Petersan}, \citenamefont {Deegan}, \citenamefont {Marder},\ and\
  \citenamefont {Swinney}}]{Petersan2004}%
  \BibitemOpen
  \bibfield  {author} {\bibinfo {author} {\bibfnamefont {P.~J.}\ \bibnamefont
  {Petersan}}, \bibinfo {author} {\bibfnamefont {R.~D.}\ \bibnamefont
  {Deegan}}, \bibinfo {author} {\bibfnamefont {M.}~\bibnamefont {Marder}},\
  and\ \bibinfo {author} {\bibfnamefont {H.~L.}\ \bibnamefont {Swinney}},\
  }\bibfield  {title} {\bibinfo {title} {Cracks in rubber under tension exceed
  the shear wave speed},\ }\href@noop {} {\bibfield  {journal} {\bibinfo
  {journal} {Phys. Rev. Lett.}\ }\textbf {\bibinfo {volume} {93}},\ \bibinfo
  {pages} {015504} (\bibinfo {year} {2004})}\BibitemShut {NoStop}%
\bibitem [{\citenamefont {Hellan}(1984)}]{Hellan1984}%
  \BibitemOpen
  \bibfield  {author} {\bibinfo {author} {\bibfnamefont {K.}~\bibnamefont
  {Hellan}},\ }\href@noop {} {\emph {\bibinfo {title} {Introduction to Fracture
  Mechanics}}}\ (\bibinfo  {publisher} {McGraw-Hill},\ \bibinfo {address} {New
  York},\ \bibinfo {year} {1984})\BibitemShut {NoStop}%
\bibitem [{\citenamefont {Buehler}(2004)}]{BuehlerThesis}%
  \BibitemOpen
  \bibfield  {author} {\bibinfo {author} {\bibfnamefont {M.~J.}\ \bibnamefont
  {Buehler}},\ }\emph {\bibinfo {title} {Atomistic and continuum studies of
  deformation and failure in brittle solids and thin film systems}},\
  \href@noop {} {Ph.D. thesis},\ \bibinfo  {school} {University of Stuttgart}
  (\bibinfo {year} {2004})\BibitemShut {NoStop}%
\bibitem [{\citenamefont {Buehler}(2008)}]{Buehler2008}%
  \BibitemOpen
  \bibfield  {author} {\bibinfo {author} {\bibfnamefont {M.~J.}\ \bibnamefont
  {Buehler}},\ }\href {https://doi.org/10.1007/978-0-387-76426-9} {\emph
  {\bibinfo {title} {Atomistic Modeling of Materials Failure}}}\ (\bibinfo
  {publisher} {Springer},\ \bibinfo {address} {New York},\ \bibinfo {year}
  {2008})\BibitemShut {NoStop}%
\bibitem [{\citenamefont {Thomson}\ \emph {et~al.}(1971)\citenamefont
  {Thomson}, \citenamefont {Hsieh},\ and\ \citenamefont {Rana}}]{Thomson1971}%
  \BibitemOpen
  \bibfield  {author} {\bibinfo {author} {\bibfnamefont {R.}~\bibnamefont
  {Thomson}}, \bibinfo {author} {\bibfnamefont {C.}~\bibnamefont {Hsieh}},\
  and\ \bibinfo {author} {\bibfnamefont {V.}~\bibnamefont {Rana}},\ }\bibfield
  {title} {\bibinfo {title} {Lattice trapping of fracture cracks},\ }\href@noop
  {} {\bibfield  {journal} {\bibinfo  {journal} {J. Appl. Phys.}\ }\textbf
  {\bibinfo {volume} {42}},\ \bibinfo {pages} {3154} (\bibinfo {year}
  {1971})}\BibitemShut {NoStop}%
\bibitem [{\citenamefont {Slepyan}(1981)}]{Slepyan1981}%
  \BibitemOpen
  \bibfield  {author} {\bibinfo {author} {\bibfnamefont {L.~I.}\ \bibnamefont
  {Slepyan}},\ }\bibfield  {title} {\bibinfo {title} {Dynamics of a crack in a
  lattice},\ }\href@noop {} {\bibfield  {journal} {\bibinfo  {journal} {Sov.
  Phys. Dokl.}\ }\textbf {\bibinfo {volume} {26}},\ \bibinfo {pages} {538}
  (\bibinfo {year} {1981})}\BibitemShut {NoStop}%
\bibitem [{\citenamefont {Slepyan}(2002)}]{Slepyan2002}%
  \BibitemOpen
  \bibfield  {author} {\bibinfo {author} {\bibfnamefont {L.~I.}\ \bibnamefont
  {Slepyan}},\ }\href@noop {} {\emph {\bibinfo {title} {Models and Phenomena in
  Fracture Mechanics}}}\ (\bibinfo  {publisher} {Springer},\ \bibinfo {address}
  {Berlin},\ \bibinfo {year} {2002})\BibitemShut {NoStop}%
\bibitem [{\citenamefont {Marder}\ and\ \citenamefont
  {Gross}(1995)}]{MarderGross1995}%
  \BibitemOpen
  \bibfield  {author} {\bibinfo {author} {\bibfnamefont {M.}~\bibnamefont
  {Marder}}\ and\ \bibinfo {author} {\bibfnamefont {S.}~\bibnamefont {Gross}},\
  }\bibfield  {title} {\bibinfo {title} {Origin of crack tip instabilities},\
  }\href {https://doi.org/10.1016/0022-5096(94)00060-I} {\bibfield  {journal}
  {\bibinfo  {journal} {J. Mech. Phys. Solids}\ }\textbf {\bibinfo {volume}
  {43}},\ \bibinfo {pages} {1} (\bibinfo {year} {1995})}\BibitemShut {NoStop}%
\bibitem [{\citenamefont {Kessler}\ and\ \citenamefont
  {Levine}(1999)}]{KesslerLevine1999}%
  \BibitemOpen
  \bibfield  {author} {\bibinfo {author} {\bibfnamefont {D.~A.}\ \bibnamefont
  {Kessler}}\ and\ \bibinfo {author} {\bibfnamefont {H.}~\bibnamefont
  {Levine}},\ }\href {https://doi.org/10.1103/PhysRevE.59.5154} {\bibfield
  {journal} {\bibinfo  {journal} {Phys. Rev. E}\ }\textbf {\bibinfo {volume}
  {59}},\ \bibinfo {pages} {5154} (\bibinfo {year} {1999})}\BibitemShut
  {NoStop}%
\bibitem [{\citenamefont {Mayo}\ \emph {et~al.}(1990)\citenamefont {Mayo},
  \citenamefont {Olafson},\ and\ \citenamefont {Goddard}}]{DREIDING1990}%
  \BibitemOpen
  \bibfield  {author} {\bibinfo {author} {\bibfnamefont {S.~L.}\ \bibnamefont
  {Mayo}}, \bibinfo {author} {\bibfnamefont {B.~D.}\ \bibnamefont {Olafson}},\
  and\ \bibinfo {author} {\bibfnamefont {W.~A.}\ \bibnamefont {Goddard},
  \bibfnamefont {III}},\ }\bibfield  {title} {\bibinfo {title} {{DREIDING}: a
  generic force field for molecular simulations},\ }\href@noop {} {\bibfield
  {journal} {\bibinfo  {journal} {J. Phys. Chem.}\ }\textbf {\bibinfo {volume}
  {94}},\ \bibinfo {pages} {8897} (\bibinfo {year} {1990})}\BibitemShut
  {NoStop}%
\bibitem [{\citenamefont {Rapp{\'e}}\ \emph {et~al.}(1992)\citenamefont
  {Rapp{\'e}}, \citenamefont {Casewit}, \citenamefont {Colwell}, \citenamefont
  {Goddard},\ and\ \citenamefont {Skiff}}]{UFF1992}%
  \BibitemOpen
  \bibfield  {author} {\bibinfo {author} {\bibfnamefont {A.~K.}\ \bibnamefont
  {Rapp{\'e}}}, \bibinfo {author} {\bibfnamefont {C.~J.}\ \bibnamefont
  {Casewit}}, \bibinfo {author} {\bibfnamefont {K.~S.}\ \bibnamefont
  {Colwell}}, \bibinfo {author} {\bibfnamefont {W.~A.}\ \bibnamefont {Goddard},
  \bibfnamefont {III}},\ and\ \bibinfo {author} {\bibfnamefont {W.~M.}\
  \bibnamefont {Skiff}},\ }\bibfield  {title} {\bibinfo {title} {{UFF}, a full
  periodic table force field for molecular mechanics and molecular dynamics
  simulations},\ }\href@noop {} {\bibfield  {journal} {\bibinfo  {journal} {J.
  Am. Chem. Soc.}\ }\textbf {\bibinfo {volume} {114}},\ \bibinfo {pages}
  {10024} (\bibinfo {year} {1992})}\BibitemShut {NoStop}%
\bibitem [{\citenamefont {van Duin}\ \emph {et~al.}(2001)\citenamefont {van
  Duin}, \citenamefont {Dasgupta}, \citenamefont {Lorant},\ and\ \citenamefont
  {Goddard}}]{ReaxFF2001}%
  \BibitemOpen
  \bibfield  {author} {\bibinfo {author} {\bibfnamefont {A.~C.~T.}\
  \bibnamefont {van Duin}}, \bibinfo {author} {\bibfnamefont {S.}~\bibnamefont
  {Dasgupta}}, \bibinfo {author} {\bibfnamefont {F.}~\bibnamefont {Lorant}},\
  and\ \bibinfo {author} {\bibfnamefont {W.~A.}\ \bibnamefont {Goddard},
  \bibfnamefont {III}},\ }\bibfield  {title} {\bibinfo {title} {{ReaxFF}: A
  reactive force field for hydrocarbons},\ }\href@noop {} {\bibfield  {journal}
  {\bibinfo  {journal} {J. Phys. Chem. A}\ }\textbf {\bibinfo {volume} {105}},\
  \bibinfo {pages} {9396} (\bibinfo {year} {2001})}\BibitemShut {NoStop}%
\bibitem [{\citenamefont {Buehler}\ \emph {et~al.}(2006)\citenamefont
  {Buehler}, \citenamefont {van Duin},\ and\ \citenamefont
  {Goddard}}]{BuehlerVanDuinGoddard2006}%
  \BibitemOpen
  \bibfield  {author} {\bibinfo {author} {\bibfnamefont {M.~J.}\ \bibnamefont
  {Buehler}}, \bibinfo {author} {\bibfnamefont {A.~C.~T.}\ \bibnamefont {van
  Duin}},\ and\ \bibinfo {author} {\bibfnamefont {W.~A.}\ \bibnamefont
  {Goddard}, \bibfnamefont {III}},\ }\bibfield  {title} {\bibinfo {title}
  {Multiparadigm modeling of dynamical crack propagation in silicon using a
  reactive force field},\ }\href@noop {} {\bibfield  {journal} {\bibinfo
  {journal} {Phys. Rev. Lett.}\ }\textbf {\bibinfo {volume} {96}},\ \bibinfo
  {pages} {095505} (\bibinfo {year} {2006})}\BibitemShut {NoStop}%
\bibitem [{\citenamefont {Tadmor}\ \emph {et~al.}(1996)\citenamefont {Tadmor},
  \citenamefont {Ortiz},\ and\ \citenamefont {Phillips}}]{Tadmor1996}%
  \BibitemOpen
  \bibfield  {author} {\bibinfo {author} {\bibfnamefont {E.~B.}\ \bibnamefont
  {Tadmor}}, \bibinfo {author} {\bibfnamefont {M.}~\bibnamefont {Ortiz}},\ and\
  \bibinfo {author} {\bibfnamefont {R.}~\bibnamefont {Phillips}},\ }\bibfield
  {title} {\bibinfo {title} {Quasicontinuum analysis of defects in solids},\
  }\href@noop {} {\bibfield  {journal} {\bibinfo  {journal} {Philos. Mag. A}\
  }\textbf {\bibinfo {volume} {73}},\ \bibinfo {pages} {1529} (\bibinfo {year}
  {1996})}\BibitemShut {NoStop}%
\bibitem [{\citenamefont {Blanc}\ \emph {et~al.}(2002)\citenamefont {Blanc},
  \citenamefont {Le~Bris},\ and\ \citenamefont {Lions}}]{BlancLeBrisLions2002}%
  \BibitemOpen
  \bibfield  {author} {\bibinfo {author} {\bibfnamefont {X.}~\bibnamefont
  {Blanc}}, \bibinfo {author} {\bibfnamefont {C.}~\bibnamefont {Le~Bris}},\
  and\ \bibinfo {author} {\bibfnamefont {P.-L.}\ \bibnamefont {Lions}},\
  }\bibfield  {title} {\bibinfo {title} {From molecular models to continuum
  mechanics},\ }\href@noop {} {\bibfield  {journal} {\bibinfo  {journal} {Arch.
  Ration. Mech. Anal.}\ }\textbf {\bibinfo {volume} {164}},\ \bibinfo {pages}
  {341} (\bibinfo {year} {2002})}\BibitemShut {NoStop}%
\bibitem [{\citenamefont {E}\ and\ \citenamefont {Ming}(2007)}]{EMing2007}%
  \BibitemOpen
  \bibfield  {author} {\bibinfo {author} {\bibfnamefont {W.}~\bibnamefont {E}}\
  and\ \bibinfo {author} {\bibfnamefont {P.}~\bibnamefont {Ming}},\ }\bibfield
  {title} {\bibinfo {title} {Cauchy--{B}orn rule and the stability of
  crystalline solids: static problems},\ }\href@noop {} {\bibfield  {journal}
  {\bibinfo  {journal} {Arch. Ration. Mech. Anal.}\ }\textbf {\bibinfo {volume}
  {183}},\ \bibinfo {pages} {241} (\bibinfo {year} {2007})}\BibitemShut
  {NoStop}%
\bibitem [{\citenamefont {de~Moura}\ and\ \citenamefont
  {Ullrich}(2021)}]{Lean4}%
  \BibitemOpen
  \bibfield  {author} {\bibinfo {author} {\bibfnamefont {L.}~\bibnamefont
  {de~Moura}}\ and\ \bibinfo {author} {\bibfnamefont {S.}~\bibnamefont
  {Ullrich}},\ }\bibfield  {title} {\bibinfo {title} {The {L}ean 4 theorem
  prover and programming language},\ }in\ \href@noop {} {\emph {\bibinfo
  {booktitle} {Automated Deduction -- CADE 28}}},\ \bibinfo {series} {Lecture
  Notes in Computer Science}, Vol.\ \bibinfo {volume} {12699}\ (\bibinfo
  {publisher} {Springer},\ \bibinfo {address} {Cham},\ \bibinfo {year} {2021})\
  pp.\ \bibinfo {pages} {625--635}\BibitemShut {NoStop}%
\bibitem [{\citenamefont {{The mathlib Community}}(2020)}]{Mathlib}%
  \BibitemOpen
  \bibfield  {author} {\bibinfo {author} {\bibnamefont {{The mathlib
  Community}}},\ }\bibfield  {title} {\bibinfo {title} {The {L}ean mathematical
  library},\ }in\ \href@noop {} {\emph {\bibinfo {booktitle} {Proceedings of
  the 9th ACM SIGPLAN International Conference on Certified Programs and Proofs
  (CPP 2020)}}}\ (\bibinfo  {publisher} {ACM},\ \bibinfo {address} {New York},\
  \bibinfo {year} {2020})\ pp.\ \bibinfo {pages} {367--381}\BibitemShut
  {NoStop}%
\bibitem [{\citenamefont {Marom}\ and\ \citenamefont
  {Buehler}(2026)}]{FormalGen}%
  \BibitemOpen
  \bibfield  {author} {\bibinfo {author} {\bibfnamefont {L.}~\bibnamefont
  {Marom}}\ and\ \bibinfo {author} {\bibfnamefont {M.~J.}\ \bibnamefont
  {Buehler}},\ }\href@noop {} {\bibinfo {title} {{FormalGen}: Agentic
  formalization and verification of physical mechanisms for compositional
  design}} (\bibinfo {year} {2026}),\ \bibinfo {note}
  {arXiv:2611.41809}\BibitemShut {NoStop}%
\bibitem [{\citenamefont {Tucker}(2002)}]{Tucker2002}%
  \BibitemOpen
  \bibfield  {author} {\bibinfo {author} {\bibfnamefont {W.}~\bibnamefont
  {Tucker}},\ }\bibfield  {title} {\bibinfo {title} {A rigorous {ODE} solver
  and {S}male's 14th problem},\ }\href@noop {} {\bibfield  {journal} {\bibinfo
  {journal} {Found. Comput. Math.}\ }\textbf {\bibinfo {volume} {2}},\ \bibinfo
  {pages} {53} (\bibinfo {year} {2002})}\BibitemShut {NoStop}%
\bibitem [{\citenamefont {Hales}\ \emph {et~al.}(2017)\citenamefont {Hales}
  \emph {et~al.}}]{Hales2017}%
  \BibitemOpen
  \bibfield  {author} {\bibinfo {author} {\bibfnamefont {T.}~\bibnamefont
  {Hales}} \emph {et~al.},\ }\bibfield  {title} {\bibinfo {title} {A formal
  proof of the {K}epler conjecture},\ }\href@noop {} {\bibfield  {journal}
  {\bibinfo  {journal} {Forum Math. Pi}\ }\textbf {\bibinfo {volume} {5}},\
  \bibinfo {pages} {e2} (\bibinfo {year} {2017})}\BibitemShut {NoStop}%
\bibitem [{\citenamefont {Sothanaphan}(2026)}]{Erdos728}%
  \BibitemOpen
  \bibfield  {author} {\bibinfo {author} {\bibfnamefont {N.}~\bibnamefont
  {Sothanaphan}},\ }\href@noop {} {\bibinfo {title} {Resolution of
  {E}rd{\H{o}}s {P}roblem \#728: a writeup of {A}ristotle's {L}ean proof}}
  (\bibinfo {year} {2026}),\ \bibinfo {note} {arXiv:2601.07421}\BibitemShut
  {NoStop}%
\bibitem [{\citenamefont {{OpenAI}}(2026)}]{OpenAINS2026}%
  \BibitemOpen
  \bibfield  {author} {\bibinfo {author} {\bibnamefont {{OpenAI}}},\
  }\href@noop {} {\bibinfo {title} {Finite-time blowup of the three-dimensional
  {N}avier--{S}tokes equations with smooth forcing}} (\bibinfo {year} {2026}),\
  \bibinfo {note} {announcement, 8 September 2026; paper with {L}ean
  formalization}\BibitemShut {NoStop}%
\bibitem [{\citenamefont {Lei}\ and\ \citenamefont {Ren}(2026)}]{LeiRen2026}%
  \BibitemOpen
  \bibfield  {author} {\bibinfo {author} {\bibfnamefont {Z.}~\bibnamefont
  {Lei}}\ and\ \bibinfo {author} {\bibfnamefont {X.}~\bibnamefont {Ren}},\
  }\href@noop {} {\bibinfo {title} {A simplified proof of finite-time blowup of
  {N}avier--{S}tokes with smooth forcing}} (\bibinfo {year} {2026}),\ \bibinfo
  {note} {arXiv:2611.41379}\BibitemShut {NoStop}%
\bibitem [{\citenamefont {Alp\"oge}(2026)}]{Alpoge2026}%
  \BibitemOpen
  \bibfield  {author} {\bibinfo {author} {\bibfnamefont {L.}~\bibnamefont
  {Alp\"oge}},\ }\href@noop {} {\bibinfo {title} {A proof of the {R}iemann
  hypothesis}} (\bibinfo {year} {2026}),\ \bibinfo {note} {posted 20 November
  2026 with a {L}ean formalization,
  \url{https://alpo.ge/remark.pdf}}\BibitemShut {NoStop}%
\bibitem [{\citenamefont {Gorbushin}\ \emph {et~al.}(2018)\citenamefont
  {Gorbushin}, \citenamefont {Vitucci}, \citenamefont {Volkov},\ and\
  \citenamefont {Mishuris}}]{Gorbushin2018}%
  \BibitemOpen
  \bibfield  {author} {\bibinfo {author} {\bibfnamefont {N.}~\bibnamefont
  {Gorbushin}}, \bibinfo {author} {\bibfnamefont {G.}~\bibnamefont {Vitucci}},
  \bibinfo {author} {\bibfnamefont {G.}~\bibnamefont {Volkov}},\ and\ \bibinfo
  {author} {\bibfnamefont {G.}~\bibnamefont {Mishuris}},\ }\href
  {https://doi.org/10.1007/s10704-017-0246-7} {\bibfield  {journal} {\bibinfo
  {journal} {Int. J. Fract.}\ }\textbf {\bibinfo {volume} {209}},\ \bibinfo
  {pages} {131} (\bibinfo {year} {2018})},\ \bibinfo {note}
  {arXiv:1704.08222}\BibitemShut {NoStop}%
\bibitem [{\citenamefont {Truskinovsky}\ and\ \citenamefont
  {Vainchtein}(2005)}]{TruskinovskyVainchtein2005}%
  \BibitemOpen
  \bibfield  {author} {\bibinfo {author} {\bibfnamefont {L.}~\bibnamefont
  {Truskinovsky}}\ and\ \bibinfo {author} {\bibfnamefont {A.}~\bibnamefont
  {Vainchtein}},\ }\bibfield  {title} {\bibinfo {title} {Kinetics of
  martensitic phase transitions: lattice model},\ }\href
  {https://doi.org/10.1137/040616942} {\bibfield  {journal} {\bibinfo
  {journal} {SIAM J. Appl. Math.}\ }\textbf {\bibinfo {volume} {66}},\ \bibinfo
  {pages} {533} (\bibinfo {year} {2005})}\BibitemShut {NoStop}%
\bibitem [{\citenamefont {Barenblatt}(1962)}]{Barenblatt1962}%
  \BibitemOpen
  \bibfield  {author} {\bibinfo {author} {\bibfnamefont {G.~I.}\ \bibnamefont
  {Barenblatt}},\ }\bibfield  {title} {\bibinfo {title} {The mathematical
  theory of equilibrium cracks in brittle fracture},\ }\href@noop {} {\bibfield
   {journal} {\bibinfo  {journal} {Adv. Appl. Mech.}\ }\textbf {\bibinfo
  {volume} {7}},\ \bibinfo {pages} {55} (\bibinfo {year} {1962})}\BibitemShut
  {NoStop}%
\bibitem [{\citenamefont {Yoffe}(1951)}]{Yoffe1951}%
  \BibitemOpen
  \bibfield  {author} {\bibinfo {author} {\bibfnamefont {E.~H.}\ \bibnamefont
  {Yoffe}},\ }\bibfield  {title} {\bibinfo {title} {The moving {G}riffith
  crack},\ }\href@noop {} {\bibfield  {journal} {\bibinfo  {journal} {Philos.
  Mag.}\ }\textbf {\bibinfo {volume} {42}},\ \bibinfo {pages} {739} (\bibinfo
  {year} {1951})}\BibitemShut {NoStop}%
\bibitem [{\citenamefont {Burridge}(1973)}]{Burridge1973}%
  \BibitemOpen
  \bibfield  {author} {\bibinfo {author} {\bibfnamefont {R.}~\bibnamefont
  {Burridge}},\ }\bibfield  {title} {\bibinfo {title} {Admissible speeds for
  plane-strain self-similar shear cracks with friction but lacking cohesion},\
  }\href@noop {} {\bibfield  {journal} {\bibinfo  {journal} {Geophys. J. R.
  Astron. Soc.}\ }\textbf {\bibinfo {volume} {35}},\ \bibinfo {pages} {439}
  (\bibinfo {year} {1973})}\BibitemShut {NoStop}%
\bibitem [{\citenamefont {Rice}\ and\ \citenamefont
  {Thomson}(1974)}]{RiceThomson1974}%
  \BibitemOpen
  \bibfield  {author} {\bibinfo {author} {\bibfnamefont {J.~R.}\ \bibnamefont
  {Rice}}\ and\ \bibinfo {author} {\bibfnamefont {R.}~\bibnamefont {Thomson}},\
  }\bibfield  {title} {\bibinfo {title} {Ductile versus brittle behaviour of
  crystals},\ }\href@noop {} {\bibfield  {journal} {\bibinfo  {journal}
  {Philos. Mag.}\ }\textbf {\bibinfo {volume} {29}},\ \bibinfo {pages} {73}
  (\bibinfo {year} {1974})}\BibitemShut {NoStop}%
\bibitem [{\citenamefont {Fineberg}\ and\ \citenamefont
  {Marder}(1999)}]{FinebergMarder1999}%
  \BibitemOpen
  \bibfield  {author} {\bibinfo {author} {\bibfnamefont {J.}~\bibnamefont
  {Fineberg}}\ and\ \bibinfo {author} {\bibfnamefont {M.}~\bibnamefont
  {Marder}},\ }\bibfield  {title} {\bibinfo {title} {Instability in dynamic
  fracture},\ }\href@noop {} {\bibfield  {journal} {\bibinfo  {journal} {Phys.
  Rep.}\ }\textbf {\bibinfo {volume} {313}},\ \bibinfo {pages} {1} (\bibinfo
  {year} {1999})}\BibitemShut {NoStop}%
\bibitem [{\citenamefont {Huang}\ and\ \citenamefont
  {Gao}(2001)}]{HuangGao2001}%
  \BibitemOpen
  \bibfield  {author} {\bibinfo {author} {\bibfnamefont {Y.}~\bibnamefont
  {Huang}}\ and\ \bibinfo {author} {\bibfnamefont {H.}~\bibnamefont {Gao}},\
  }\bibfield  {title} {\bibinfo {title} {Intersonic crack propagation---{P}art
  {I}: {T}he fundamental solution},\ }\href@noop {} {\bibfield  {journal}
  {\bibinfo  {journal} {J. Appl. Mech.}\ }\textbf {\bibinfo {volume} {68}},\
  \bibinfo {pages} {169} (\bibinfo {year} {2001})}\BibitemShut {NoStop}%
\bibitem [{\citenamefont {Buehler}\ \emph {et~al.}(2004)\citenamefont
  {Buehler}, \citenamefont {Gao},\ and\ \citenamefont
  {Huang}}]{BuehlerGaoHuang2004}%
  \BibitemOpen
  \bibfield  {author} {\bibinfo {author} {\bibfnamefont {M.~J.}\ \bibnamefont
  {Buehler}}, \bibinfo {author} {\bibfnamefont {H.}~\bibnamefont {Gao}},\ and\
  \bibinfo {author} {\bibfnamefont {Y.}~\bibnamefont {Huang}},\ }\bibfield
  {title} {\bibinfo {title} {Atomistic and continuum studies of stress and
  strain fields near a rapidly propagating crack in a harmonic lattice},\
  }\href@noop {} {\bibfield  {journal} {\bibinfo  {journal} {Theor. Appl.
  Fract. Mech.}\ }\textbf {\bibinfo {volume} {41}},\ \bibinfo {pages} {21}
  (\bibinfo {year} {2004})}\BibitemShut {NoStop}%
\bibitem [{\citenamefont {Buehler}\ \emph {et~al.}(2007)\citenamefont
  {Buehler}, \citenamefont {Tang}, \citenamefont {van Duin},\ and\
  \citenamefont {Goddard}}]{BuehlerTang2007}%
  \BibitemOpen
  \bibfield  {author} {\bibinfo {author} {\bibfnamefont {M.~J.}\ \bibnamefont
  {Buehler}}, \bibinfo {author} {\bibfnamefont {H.}~\bibnamefont {Tang}},
  \bibinfo {author} {\bibfnamefont {A.~C.~T.}\ \bibnamefont {van Duin}},\ and\
  \bibinfo {author} {\bibfnamefont {W.~A.}\ \bibnamefont {Goddard},
  \bibfnamefont {III}},\ }\bibfield  {title} {\bibinfo {title} {Threshold crack
  speed controls dynamical fracture of silicon single crystals},\ }\href@noop
  {} {\bibfield  {journal} {\bibinfo  {journal} {Phys. Rev. Lett.}\ }\textbf
  {\bibinfo {volume} {99}},\ \bibinfo {pages} {165502} (\bibinfo {year}
  {2007})}\BibitemShut {NoStop}%
\bibitem [{\citenamefont {Gao}\ \emph {et~al.}(2004)\citenamefont {Gao},
  \citenamefont {Ji}, \citenamefont {Buehler},\ and\ \citenamefont
  {Yao}}]{GaoJiBuehlerYao2004}%
  \BibitemOpen
  \bibfield  {author} {\bibinfo {author} {\bibfnamefont {H.}~\bibnamefont
  {Gao}}, \bibinfo {author} {\bibfnamefont {B.}~\bibnamefont {Ji}}, \bibinfo
  {author} {\bibfnamefont {M.~J.}\ \bibnamefont {Buehler}},\ and\ \bibinfo
  {author} {\bibfnamefont {H.}~\bibnamefont {Yao}},\ }\bibfield  {title}
  {\bibinfo {title} {Flaw tolerant bulk and surface nanostructures of
  biological systems},\ }\href@noop {} {\bibfield  {journal} {\bibinfo
  {journal} {Mech. Chem. Biosyst.}\ }\textbf {\bibinfo {volume} {1}},\ \bibinfo
  {pages} {37} (\bibinfo {year} {2004})}\BibitemShut {NoStop}%
\bibitem [{\citenamefont {Tang}\ \emph {et~al.}(2009)\citenamefont {Tang},
  \citenamefont {Buehler},\ and\ \citenamefont {Moran}}]{TangBuehlerMoran2009}%
  \BibitemOpen
  \bibfield  {author} {\bibinfo {author} {\bibfnamefont {H.}~\bibnamefont
  {Tang}}, \bibinfo {author} {\bibfnamefont {M.~J.}\ \bibnamefont {Buehler}},\
  and\ \bibinfo {author} {\bibfnamefont {B.}~\bibnamefont {Moran}},\ }\bibfield
   {title} {\bibinfo {title} {A constitutive model of soft tissue: from
  nanoscale collagen to tissue continuum},\ }\href@noop {} {\bibfield
  {journal} {\bibinfo  {journal} {Ann. Biomed. Eng.}\ }\textbf {\bibinfo
  {volume} {37}},\ \bibinfo {pages} {1117} (\bibinfo {year}
  {2009})}\BibitemShut {NoStop}%
\bibitem [{\citenamefont {Dimas}\ and\ \citenamefont
  {Buehler}(2014)}]{DimasBuehler2014}%
  \BibitemOpen
  \bibfield  {author} {\bibinfo {author} {\bibfnamefont {L.~S.}\ \bibnamefont
  {Dimas}}\ and\ \bibinfo {author} {\bibfnamefont {M.~J.}\ \bibnamefont
  {Buehler}},\ }\bibfield  {title} {\bibinfo {title} {Modeling and additive
  manufacturing of bio-inspired composites with tunable fracture mechanical
  properties},\ }\href@noop {} {\bibfield  {journal} {\bibinfo  {journal} {Soft
  Matter}\ }\textbf {\bibinfo {volume} {10}},\ \bibinfo {pages} {4436}
  (\bibinfo {year} {2014})}\BibitemShut {NoStop}%
\bibitem [{\citenamefont {Yu}\ \emph {et~al.}(2019)\citenamefont {Yu},
  \citenamefont {Qin},\ and\ \citenamefont {Buehler}}]{YuQinBuehler2019}%
  \BibitemOpen
  \bibfield  {author} {\bibinfo {author} {\bibfnamefont {C.-H.}\ \bibnamefont
  {Yu}}, \bibinfo {author} {\bibfnamefont {Z.}~\bibnamefont {Qin}},\ and\
  \bibinfo {author} {\bibfnamefont {M.~J.}\ \bibnamefont {Buehler}},\
  }\bibfield  {title} {\bibinfo {title} {Artificial intelligence design
  algorithm for nanocomposites optimized for shear crack resistance},\
  }\href@noop {} {\bibfield  {journal} {\bibinfo  {journal} {Nano Futures}\
  }\textbf {\bibinfo {volume} {3}},\ \bibinfo {pages} {035001} (\bibinfo {year}
  {2019})}\BibitemShut {NoStop}%
\bibitem [{\citenamefont {Ni}\ and\ \citenamefont
  {Buehler}(2024)}]{NiBuehler2024}%
  \BibitemOpen
  \bibfield  {author} {\bibinfo {author} {\bibfnamefont {B.}~\bibnamefont
  {Ni}}\ and\ \bibinfo {author} {\bibfnamefont {M.~J.}\ \bibnamefont
  {Buehler}},\ }\bibfield  {title} {\bibinfo {title} {{MechAgents}: Large
  language model multi-agent collaborations can solve mechanics problems,
  generate new data, and integrate knowledge},\ }\href@noop {} {\bibfield
  {journal} {\bibinfo  {journal} {Extreme Mech. Lett.}\ }\textbf {\bibinfo
  {volume} {67}},\ \bibinfo {pages} {102131} (\bibinfo {year}
  {2024})}\BibitemShut {NoStop}%
\bibitem [{\citenamefont {Ghafarollahi}\ and\ \citenamefont
  {Buehler}(2025)}]{SciAgents2025}%
  \BibitemOpen
  \bibfield  {author} {\bibinfo {author} {\bibfnamefont {A.}~\bibnamefont
  {Ghafarollahi}}\ and\ \bibinfo {author} {\bibfnamefont {M.~J.}\ \bibnamefont
  {Buehler}},\ }\bibfield  {title} {\bibinfo {title} {{SciAgents}: Automating
  scientific discovery through bioinspired multi-agent intelligent graph
  reasoning},\ }\href@noop {} {\bibfield  {journal} {\bibinfo  {journal} {Adv.
  Mater.}\ }\textbf {\bibinfo {volume} {37}},\ \bibinfo {pages} {2413523}
  (\bibinfo {year} {2025})}\BibitemShut {NoStop}%
\end{thebibliography}
\end{document}